\documentclass[12pt]{article}

\usepackage[utf8]{inputenc}
\usepackage[T1]{fontenc}
\usepackage{lmodern}
\usepackage[margin=1in]{geometry}
\usepackage{setspace}
\usepackage{graphicx}
\usepackage{pdfpages}
\usepackage{microtype}
\usepackage{float}
\usepackage{booktabs}
\usepackage{array}
\usepackage{tabularx}
\usepackage{siunitx}
\usepackage{amsmath}
\usepackage{amssymb}
\usepackage{textcomp}
\usepackage{enumitem}
\usepackage{xcolor}
\usepackage[noadjust]{cite}

\usepackage[hidelinks]{hyperref}
\usepackage{xurl}
\usepackage{cleveref}

\usepackage{titlesec}
\titleformat{\section}{\normalfont\normalsize\bfseries}{}{0pt}{\MakeUppercase}
\titleformat{\subsection}{\normalfont\normalsize\bfseries}{}{0pt}{}
\titleformat{\subsubsection}{\normalfont\normalsize}{}{0pt}{}
\titleformat{\paragraph}[runin]{\normalfont\normalsize\itshape}{}{0pt}{}[.]

\newcolumntype{L}{>{\raggedright\arraybackslash}X}
\newcolumntype{R}{>{\raggedleft\arraybackslash}X}
\newcolumntype{C}{>{\centering\arraybackslash}X}
\newcolumntype{P}[1]{>{\raggedright\arraybackslash}p{#1}}
\newcolumntype{Q}[1]{>{\centering\arraybackslash}p{#1}}

\makeatletter
\@ifundefined{TODOoff}{%
  \newcommand{\TODO}[1]{\textbf{\textcolor{red}{[ACTION: #1]}}}%
}{%
  \newcommand{\TODO}[1]{}%
}
\makeatother

\newcommand{\sig}{\textsuperscript{$\star$}}
\newcommand{\cnt}[1]{\,{\scriptsize(#1)}}
\newcommand{\cntbf}[1]{\,{\scriptsize\textbf{(#1)}}}
\newcommand{\doi}[1]{\href{https://doi.org/#1}{\nolinkurl{#1}}}

\newcommand{\PROMPTRANGEALL}{3.3}

\begin{document}

\begin{titlepage}
\begin{flushleft}
{\large\bfseries Annotation overlap and publication-level dependence in
rare-disease gene-prioritisation benchmarks: an evaluation framework applied to
a retrieval-augmented language-model system\par}

\bigskip
Johanna Angulo, MSc\textsuperscript{1};
Hector Espinos-Morato, PhD\textsuperscript{2};
V\'ictor Yeste, PhD\textsuperscript{2}

\medskip
\textsuperscript{1}Escuela de Doctorado, Universidad Europea de Madrid,
Villaviciosa de Od\'on, Madrid, Spain\\
\textsuperscript{2}School of Sciences, Engineering and Design, Universidad
Europea de Valencia, Valencia, Spain

\medskip
\textbf{Corresponding author:} Hector Espinos-Morato, School of Sciences,
Engineering and Design, Universidad Europea de Valencia, Passeig de
l'Albereda,~7, 46010 Valencia, Spain. Email:
\nolinkurl{hector.espinos@universidadeuropea.es}.

\medskip
ORCID iDs: J.~Angulo 0009-0005-6965-0604; H.~Espinos-Morato
0000-0002-4089-1368; V.~Yeste 0000-0002-3660-8347.

\medskip
\textbf{Keywords:} Rare Diseases; Benchmarking; Large Language Models; Natural
Language Processing; Phenotype

\end{flushleft}
\end{titlepage}

\section*{Abstract}
\textbf{Objective:} Clinical AI benchmarks, including for rare-disease gene
prioritisation, are often transcribed from published case reports that may
already be curated into the evaluated tools' knowledge resources, even with one case per publication; cases sharing a publication are not independent. Our framework measures this overlap per
case and clusters inference on source publication.

\textbf{Materials and Methods:} On \num{1047} Phenopacket Store cases from 415
publications (50-gene candidate lists), we evaluated Exomiser, LIRICAL, a
model-free phenotype-similarity ranker, GenoAgent (a
retrieval-augmented agent) and its no-retrieval language-model control. Top-1
accuracy was stratified by whether the causal disease's HPO annotations cite the
source publication, with system-by-overlap interaction and
publication-clustered inference.

\textbf{Results:} Overlap affected \SI{73.1}{\percent} of cases. LIRICAL, which
reads those annotations, fell from 0.978 to 0.777 on overlap-absent cases, losing its
23-point lead over Exomiser, while every system not reading them rose (clustered interaction $p \le 1.3\times10^{-6}$), even after curation-depth adjustment. The
model-free ranker had the highest full-cohort score (0.926). On overlap-absent cases,
GenoAgent beat both curated tools case-level ($p = 0.015$, $0.014$) but not
clustered ($p = 0.45$, $0.41$): 20 of 22 net
discordances came from one publication. On those cases, retrieval and the agentic
workflow added 0.191 over the same language model ($p < 0.001$).

\textbf{Discussion:} Accounting for dependence among cases from the same publication materially changes statistical inference, and overlap reorders the leaderboard; a
case-level analysis would have reported an unsupported superiority claim.

\textbf{Conclusion:} Benchmarks built from published cases should report
knowledge-source overlap and publication-clustered uncertainty; the flag and
code are openly released.

\clearpage

\section{Introduction}
Rare diseases are individually rare but collectively common: an estimated
\SIrange{3.5}{5.9}{\percent} of the population ($\sim$300~million people) is
affected by more than 7,000 conditions.\cite{r1,r2} Patients wait 5--7~years for a
molecular diagnosis,\cite{r3} and roughly half remain undiagnosed after exome or
genome sequencing,\cite{r4} often because variants of uncertain significance
cannot be interpreted under the ACMG/AMP framework.\cite{r5} Phenotype-driven tools built on curated knowledge
bases face a structural limit: curation lags publication by a 2--5-year cycle, so
associations that exist only in the primary literature remain inaccessible.

The same curated resources create an evaluation problem that reaches beyond rare
disease. Benchmarks transcribed from published case reports can violate two routine evaluation assumptions. First, a case's source publication may already have been curated
into the knowledge resource an evaluated tool reads, so the tool can be scored on
cases whose phenotype--disease associations that resource already encodes.
Second, cases from one publication are not independent: they are nested within source publications, which constitute the clustering units for statistical inference, and
evaluations that resample cases report intervals that are too narrow. The second
problem is most consequential in precisely the overlap-stratified comparisons
needed to diagnose the first. These concerns extend beyond rare-disease gene prioritisation to other clinical AI benchmarks derived from published cases.\cite{K1,K2} Knowledge-source overlap is relevant even when each publication contributes a single case, whereas publication-level dependence must be accounted for whenever multiple cases originate from the same source.

We use the term \emph{contamination} in its structural sense: overlap between the
evaluation cases and a resource the system consumes, a concern closely related to
training-data leakage\cite{r6,J1} and to the circularity first characterised for
variant-effect predictors.\cite{r7} This definition deliberately separates the
\emph{presence} of overlap from its \emph{exploitation}.\cite{r47}
Inference-time contamination occurs when a system reads a knowledge resource
curated from a case's own source publication; it is measured per case by the
annotation-overlap flag. Training-time contamination, in which a source
publication may appear in a language model's pretraining data, is not measured
here. Annotation-overlap absence should therefore not be interpreted as evidence that a benchmark case is free from other forms of contamination. Whether either form is exploited is an empirical question, so all
statements about the effect of overlap are associational.

The objective is an evaluation framework that jointly accounts for
source-publication annotation overlap and dependence among cases from the same
publication. GenoAgent, a literature-grounded retrieval-augmented
agentic system, provides the application context; the cohort, the per-case
overlap flag and the candidate lists are defined and released in a companion
resource paper.\cite{r42} The novelty claimed is methodological. The framework
(i)~stratifies results by a per-case annotation-overlap flag; (ii)~interprets the
overlap contrast through a system-by-overlap interaction analysis rather than as an
absolute comparison; (iii)~separates annotation exposure from curation depth, the
strongest competing explanation; and (iv)~clusters all inference on source
publication. Applied to Phenopacket Store, it revises two conclusions a
standard case-level analysis would reach: that LIRICAL leads Exomiser by 23
points, and that the language-model system outperforms both.

\section{Background and Significance}
The dominant paradigm in rare-disease gene prioritisation is phenotype-driven:
candidate genes are re-ranked by similarity between the patient's phenotype and a
curated database of disease--phenotype associations.\cite{r11} The Human
Phenotype Ontology (HPO),\cite{r12} the GA4GH Phenopacket schema,\cite{r13}
Phenopacket Store\cite{r14} and PhEval\cite{r15} supply the vocabulary, case
representation, corpus and comparison harness. Exomiser\cite{r16} integrates HPO
disease--phenotype associations with model-organism and protein--protein
interaction data; LIRICAL\cite{r17} computes per-gene
likelihood ratios directly from the \texttt{phenotype.hpoa} annotation file; and
Phen2Gene\cite{r18} and AI-MARRVEL\cite{r19} extend the family. Benchmark
construction matters: idealised phenotype input can
overstate Exomiser's top-1 accuracy by roughly 24 percentage points relative to
real patient exomes.\cite{r10} Leakage has been documented for machine learning
in genomics, and recent work has called for training-overlap
transparency.\cite{r8,r9} To our knowledge, none formally stratifies
performance by training-data overlap. The closest exception, SHEPHERD,\cite{r43} argues against leakage post hoc from a system-level observation, not a per-case instrument.

Retrieval-augmented generation (RAG)\cite{r20} grounds a generative model in a
frozen corpus rather than in parametric memory, which matters where citation
traceability is required;\cite{r21,r22} in clinical informatics it has been
evaluated as an efficient alternative to long-context input for reasoning over
electronic health records.\cite{J3} Agentic systems decompose tasks across
specialised LLM agents coordinated through a shared state graph.\cite{r27,r28,r29}
Two contemporaneous systems also evaluate on Phenopacket Store: LiteOdyssey,\cite{r45}
and
RareSeek-R1.\cite{r46} Both stratify or ground on curated resources whose overlap with the
benchmark's source publications is not measured. The closest published
comparator, DeepRare,\cite{r30} emits ranked diseases from curated knowledge
bases plus live web search, and so differs in
output unit, knowledge source and deployment model.

Benchmark cases transcribed from case reports inherit the clustering of their
sources. GraphRareBench\cite{r44} reports case-clustered resampling, but its
cases are derived from ontology records rather than transcribed from case
reports, so there is no source publication to cluster on. To our knowledge, no
published rare-disease gene-prioritisation evaluation on Phenopacket Store
clusters inference on source publication; the Results show that the consequence
is large.

\section{Materials and Methods}
\subsection{Scope of the claims}
GenoAgent combines established components and
is not itself claimed as a contribution. The flag, cohort, candidate
lists and metadata layers are released with the companion paper
(P1),\cite{r42,d1,d2} as is the index build recipe.\cite{d3}

\subsection{Cohort and candidate lists}
The analysis cohort comprised \num{1047} Phenopacket Store v0.1.26 cases, each
with exactly one ascertained causal gene. Cases were drawn by disproportionate
stratified sampling (seed 42): 250 developmental, 300 immunological, 250
metabolic and 247 neurological. The eligible pool comprised \num{4670} of
\num{9588} screened phenopackets (Supplementary Section~S9); the retrieval index
never gated membership. Source publications span 1988 to 2025, a range the index, built to 2026-05,
contains in full.

Every system ranked the same 50-gene candidate list per case: one causal gene and
49 benchmark distractors. Of two case-paired variants, the \emph{standard} used 49 uniformly
random HGNC protein-coding genes (per-case BLAKE2b seed). The \emph{hard} variant
used the 49 phenotypically most similar genes by best-match-average HPO Resnik
similarity over \texttt{genes\_to\_phenotype}, excluding genes annotated to the
indexed causal disease.\cite{r42} Difficulty therefore varies orthogonally to
overlap, with an identical overlap-absent split ($n = 282$) in both variants.
Distractors are benchmark negatives, not proven clinical negatives
(Supplementary Section~S9).

\subsection{Index construction and prompt design}
Retrieval runs against a frozen PMC Open Access index of \num{52777395} chunks
built to 2026-05. Retrieval is hybrid: dense and BM25 sparse results are combined
by reciprocal rank fusion (hybrid retrieval outperformed dense-only retrieval in
a recent clinical RAG evaluation\cite{J2}) and, in Cells L and S
below, rescored by the MedCPT cross-encoder.\cite{r26} The LLM-as-Evidence-Aggregator (LEA) reads three chunks
for each of the top 15 candidates in a single pass at temperature 0 with seed
42. No cohort case and no ablation case was used to develop or tune the prompt
(Supplementary Section~S17).

\subsection{Comparator systems}
All systems were run phenotype-only, without variant calls, the regime that
isolates the publication--curation lag (Limitation~\ref{lim:closed}).

\textbf{Cell K} is Exomiser\cite{r16} v14.0.2 (\texttt{2402} bundle,
\texttt{phenotype-only} preset). \textbf{Cell
M} is LIRICAL\cite{r17} v2.4.0, likelihood-ratio ranking over
\texttt{phenotype.hpoa}. \textbf{Cell D} is the deterministic LangGraph pipeline
(Planner $\to$ Retriever $\to$ Critic $\to$ Synthesiser) over the hybrid index
(10 chunks per gene), without rerank or LEA. \textbf{Cell L} is Cell D plus
MedCPT reranking. \textbf{Cell S} (GenoAgent) is Cell L plus the LEA: a locally
served Qwen3-8B\cite{r35} (vLLM 0.20.1 with PagedAttention\cite{r36}) that emits
a ranked list with per-gene rationales and PMC citations (Figure~1).
\textbf{Cell N} is a post-hoc rank-level ensemble of M and S by reciprocal rank
fusion ($k = 60$).\cite{r37} \textbf{Cell O}, the no-retrieval control, has the same
Qwen3-8B rank the candidates from parametric knowledge alone, isolating the joint
contribution of retrieval and the agentic workflow. \textbf{Cell R} ranks candidates by symmetric
best-match-average Resnik similarity to the case's HPO profile over
\texttt{genes\_to\_phenotype}, with no model or retrieval: a phenotype-similarity floor on the standard lists and, because the
hard distractors were selected under this measure, a bound on that variant's
construction bias. Tie-handling, the Cell~O fallback and the exclusion of
DeepRare and Phen2Gene are in Supplementary Section~S18.

\begin{figure}[!htbp]
\centering
\includegraphics[width=\textwidth]{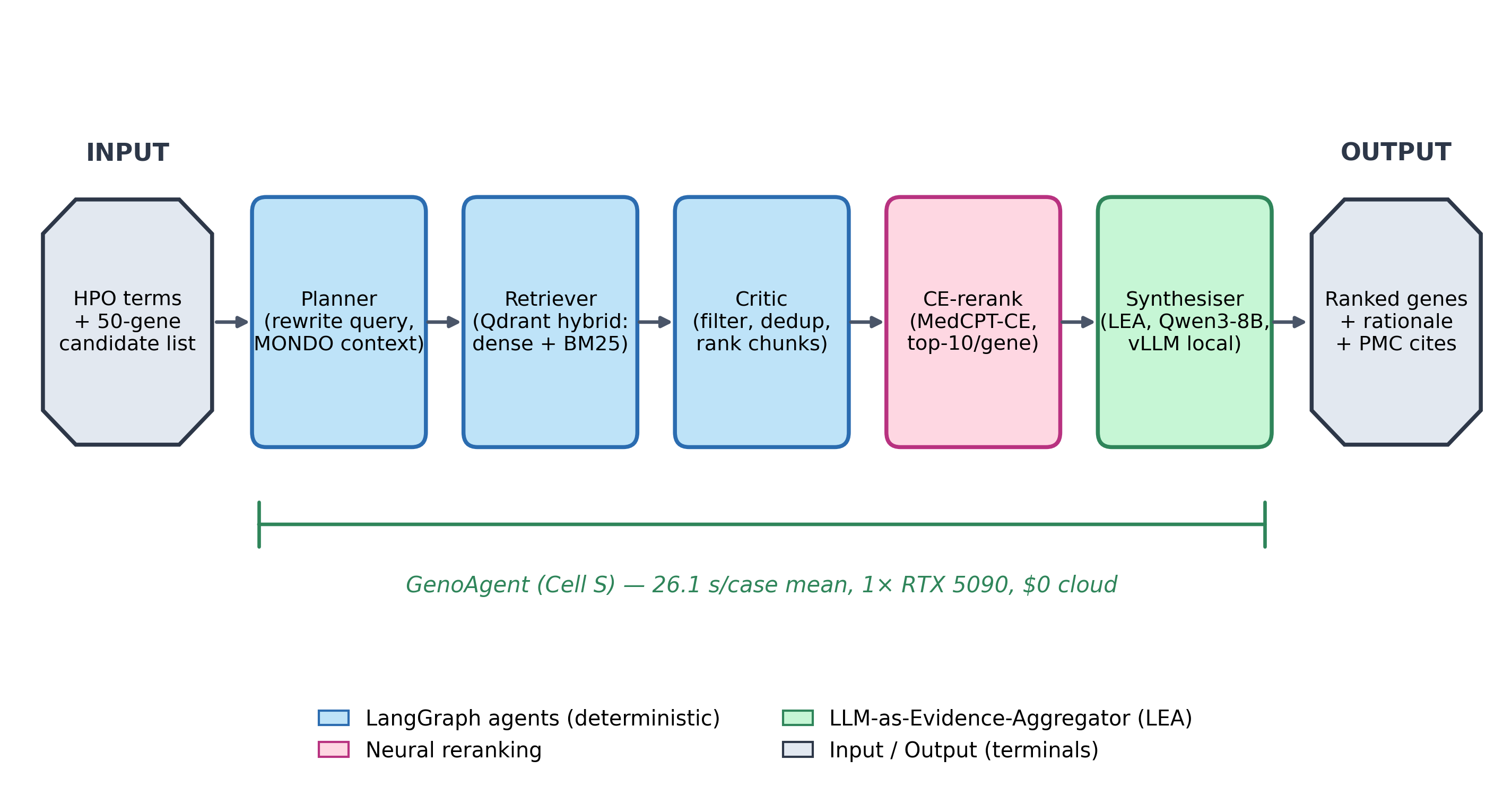}
\caption{The evaluated system's architecture: HPO terms $\to$ Planner
$\to$ Retriever (Qdrant hybrid dense+BM25) $\to$ Critic $\to$ cross-encoder
rerank (MedCPT) $\to$ Synthesiser (LEA over Qwen3-8B, served locally by vLLM)
$\to$ ranked genes with rationales and PMC citations. Mean end-to-end latency
26.1~s/case on one RTX~5090.}
\label{fig:architecture}
\end{figure}

\paragraph{The baselines' knowledge sources are not interchangeable}
LIRICAL scores directly from \texttt{phenotype.hpoa}, the file against which the
flag is computed, so the flag is a close exposure proxy for it. Exomiser reads
HPO annotations bundled in its \texttt{2402} release (built February 2024), not
the pinned 2026-02-16 file, plus model-organism and interaction data; the flag's
differential validity, not robustness, is the primary reason to expect Exomiser
not to show LIRICAL's pattern.

\subsection{Metrics and statistical inference}
The primary metric was top-1 accuracy; top-5, top-10, MRR and NDCG@10 are
secondary.

\paragraph{Inference clusters on source publication}
The \num{1047} cases derive from 415 unique publications (mean 2.5, median 1,
maximum 42 cases per publication). Cases from one publication share a source,
frequently a causal gene and, by construction, the overlap flag, so case-level
resampling understates variance. P1 recommends clustering on source
PMID.\cite{r42} Every point estimate and paired difference therefore carries a
publication-level bootstrap \SI{95}{\percent} CI:\cite{r38} the 415 publications
are resampled with replacement, retaining all their cases (\num{10000} resamples,
seed 42). Paired differences are tested with a cluster-level permutation test on
the per-case discordance indicator, flipping signs one whole publication at a
time (\num{10000} permutations, seed 42). The case-level exact McNemar
test\cite{r39} and case-level bootstrap CI are reported alongside, making the
effect of clustering visible.

\paragraph{Primary endpoint}
The primary endpoint was top-1 superiority of Cell S over each curated baseline
on the overlap-absent subset, a family of two tests. Motivated by an anomalous
initial LIRICAL result, the overlap analysis was specified before the flag was
computed but after full-cohort results were known; the primary-family
designation, multiplicity correction and clustering were added later, so the
analysis is retrospectively specified (Supplementary Section~S2). Comparisons
surviving Holm correction at $\alpha = 0.05$ on the clustered $p$-value are
marked\sig.

\paragraph{System-by-overlap interaction and design weighting}
A logistic generalised estimating equation (GEE) of top-1 on system, overlap
status and their interaction (LIRICAL as reference), clustered on source
publication, tested the interaction; an identity-link GEE expresses it in
percentage points (sensitivity models in Supplementary Table~S16).
Horvitz--Thompson design-weighted estimates\cite{r40} (weights 1.86 / 1.30 /
2.69 / 12.58) correct for the disproportionate sampling (Supplementary
Table~S3).

\subsection{Stratification, judging and ablations}
Results were re-aggregated on the full cohort, the overlap-present subset
($n = 765$, 322 publications) and the overlap-absent subset ($n = 282$, 93
publications). Stratification used the per-case \texttt{annotation\_overlap} flag
defined in P1:\cite{r42} 1 if the case's source PMID is cited by
\texttt{phenotype.hpoa} v2026-02-16 as a reference for at least one HPO
annotation of the causal gene's OMIM disease(s), and 0 otherwise. Recency
analyses used the 2020-01-01 split (pre-2020 $n = 601$; post-2020 $n = 446$).

A case is flagged overlap-present precisely when its disease is well enough
curated for its source paper to have been read into \texttt{phenotype.hpoa}, so
overlap status is entangled with curation depth. To separate the two, we computed
a per-case \texttt{annotation\_density}: the number of \texttt{phenotype.hpoa}
v2026-02-16 rows for the case's OMIM disease(s), excluding every row that cites
the case's own source PMID. Excluding annotations citing the case's own source publication provides a measure of curation depth supported by independent sources, although it does not eliminate confounding between annotation density and overlap status. The overlap effect was then re-estimated
adjusted for $\log(1+\text{density})$ in a linear-probability GEE clustered on
source publication, and separately within density quintiles as a check that
assumes no functional form.

Rationale grounding against hallucination\cite{r31} was scored
with RAGAS faithfulness\cite{r32} by a GPT-4o judge (\texttt{gpt-4o-2024-08-06},
temperature 0) from a different model family than the system under
test\cite{r33,r34} (Supplementary Sections~S7--S8). Saved LEA prompts were
replayed against Qwen3-32B-Instruct, Claude Sonnet~4.6 and DeepSeek-V3-0324
($n = 300$) and two paraphrased instructions ($n = 152$), retrieval held
constant (Supplementary Sections~S5--S6).

The study is reported in accordance with TRIPOD-LLM\cite{r41}
(Supplementary Table~S1).

\section{Results}
\subsection{Overall evaluation}
\label{sec:overall}
On the full cohort (\Cref{tab:centrepiece}) GenoAgent's top-1 margin over Exomiser, $+0.035$, is
significant under case-level inference (McNemar $p = 0.019$) but not under
publication-clustered inference (permutation $p = 0.204$, clustered CI
$[-0.013, +0.090]$). Rerank contributed $+0.238$ and the LEA a further
$+0.028$ (both clustered $p < 0.001$\sig). The LLM-only control wasfar above the $1/50$ chance rate, yet $0.215$ below GenoAgent (clustered
$p < 0.001$); its 5-pp lead over Cell D reflects Cell D's rank-1 ties
(Supplementary Section~S18). Other metrics
are in Supplementary Table~S13.

\begin{table}[!htbp]
\centering
\caption{Top-1 accuracy (with counts) for every system on the full cohort and both
overlap strata of the standard candidate lists, and on the full cohort and the
overlap-absent subset of the hard lists. Publication counts are given because
they, not case counts, govern precision. The LLM-only control (Cell~O) was not run
on the hard variant. Top-5, top-10, MRR and NDCG@10 for every cell and subset are
Supplementary Table~S13. Produced by \texttt{scripts/eval/revision/metric\_audit.py},
Cell~R by \texttt{resnik\_ranker.py}.}
\label{tab:centrepiece}
\footnotesize
\setlength{\tabcolsep}{3pt}
\begin{tabularx}{\textwidth}{@{}c L r r r r r@{}}
\toprule
& & \multicolumn{3}{c}{\textbf{Standard lists (random)}} &
\multicolumn{2}{c}{\textbf{Hard lists (phen.-similar)}} \\
\cmidrule(lr){3-5}\cmidrule(lr){6-7}
\textbf{Cell} & \textbf{System} & \textbf{Full} & \textbf{Ovl-pres.} &
\textbf{Ovl-abs.} & \textbf{Full} & \textbf{Ovl-abs.} \\
 & & \scriptsize 1047\,/\,415~pub & \scriptsize 765\,/\,322~pub &
 \scriptsize 282\,/\,93~pub & \scriptsize 1047\,/\,415~pub & \scriptsize 282\,/\,93~pub \\
\midrule
K & Exomiser (HPO-only)  & 0.691\cnt{723} & 0.658\cnt{503} & 0.780\cnt{220} & 0.258\cnt{270} & 0.238\cnt{67} \\
M & LIRICAL (HPO-only)   & 0.924\cnt{967} & 0.978\cnt{748} & 0.777\cnt{219} & 0.642\cnt{672} & 0.284\cnt{80} \\
D & Multi-agent baseline & 0.460\cnt{482} & 0.455\cnt{348} & 0.475\cnt{134} & 0.138\cnt{145} & 0.110\cnt{31} \\
L & \mbox{+CE-rerank}     & 0.698\cnt{731} & 0.652\cnt{499} & 0.823\cnt{232} & 0.229\cnt{240} & 0.291\cnt{82} \\
S & \textbf{GenoAgent}   & 0.726\cnt{760} & 0.677\cnt{518} & \textbf{0.858}\cntbf{242} & 0.303\cnt{317} & \textbf{0.390}\cntbf{110} \\
N & RRF ensemble         & 0.776\cnt{812} & 0.748\cnt{572} & 0.851\cnt{240} & 0.425\cnt{445} & 0.316\cnt{89} \\
O & LLM-only (no retr.)  & 0.511\cnt{535} & 0.454\cnt{347} & 0.667\cnt{188} & --- & --- \\
R & Resnik BMA (sim.\ floor) & 0.926\cnt{969} & 0.973\cnt{744} & 0.798\cnt{225} & 0.572\cnt{599} & 0.245\cnt{69} \\
\bottomrule
\end{tabularx}
\end{table}

\subsection{Annotation-overlap stratification}
\label{sec:overlap}
We verified that the flag indexes the annotation set the tool actually read: LIRICAL's
\texttt{phenotype.hpoa} is byte-identical (SHA-256 \texttt{5d7aedee\ldots}) to
the pinned release against which it is computed. The cohort-wide overlap rate was
\SI{73.1}{\percent} ($765/\num{1047}$), from \SI{63.2}{\percent} developmental to
\SI{86.3}{\percent} immunological. On the overlap-absent subset LIRICAL fell from
0.978 to 0.777, statistically indistinguishable from Exomiser ($\Delta = -0.004$,
$p = 1.000$ both case-level and clustered), despite a 23-point apparent lead on
the full cohort (Figure~2).

\begin{figure}[!htbp]
\centering
\includegraphics[width=\textwidth]{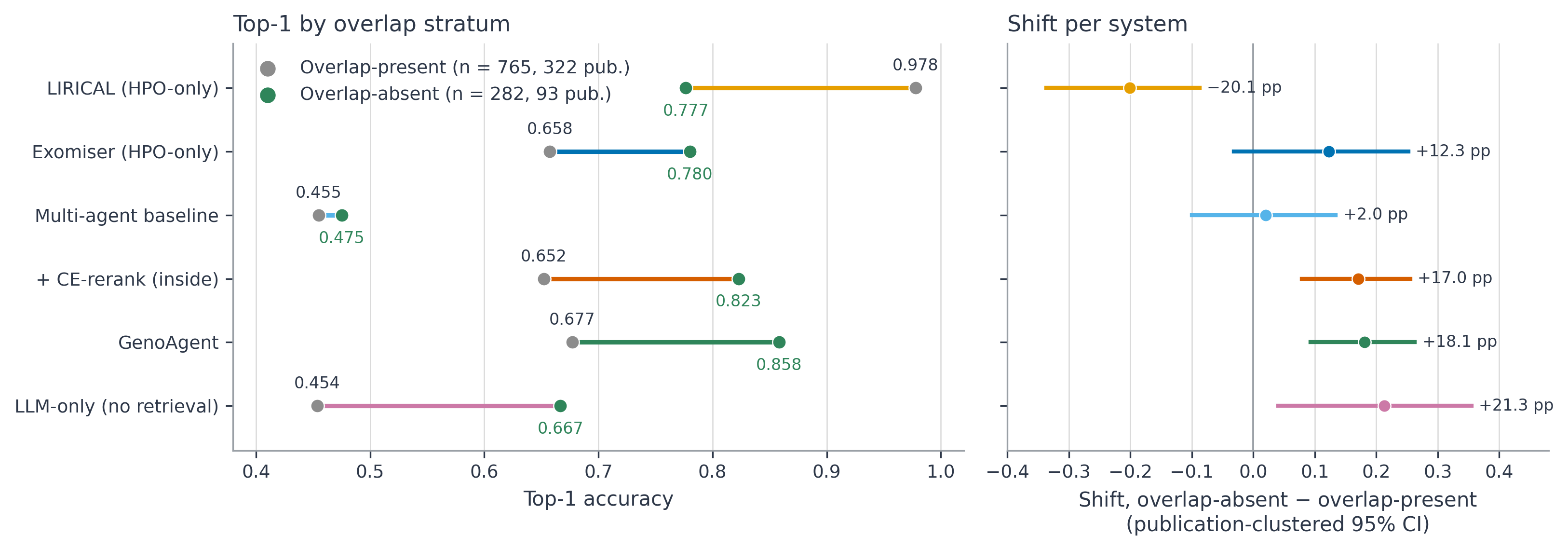}
\caption{Top-1 accuracy on the overlap-present and overlap-absent
subsets for each system (left) and the shift between them with a
publication-clustered \SI{95}{\percent} bootstrap interval (right). LIRICAL,
which scores directly from the file against which the overlap flag is computed,
is the only one of the six systems shown whose top-1 falls; the Resnik similarity ranker (Cell~R, not shown), which also reads the curated annotations, falls as well (Table~1).}
\label{fig:overlap}
\end{figure}

\subsubsection{A system-by-overlap interaction analysis}
Absolute cross-subset comparisons mislead: every evaluated system that did not
read the pinned HPO annotation release (\texttt{phenotype.hpoa} or its
derivative \texttt{genes\_to\_phenotype}) scores \emph{higher} on the
overlap-absent subset (\Cref{tab:did}): LLM-only $+21.3$~pp, GenoAgent $+18.1$,
rerank $+17.0$, Exomiser $+12.3$. A system with no annotation input gaining 21~pp
shows the subset is easier and differently composed.

The more informative comparison is therefore a descriptive difference-in-differences contrast, tested as a system-by-overlap interaction. Against the common shift,
LIRICAL alone among the systems in \Cref{tab:did} moves in the opposite direction ($-20.1$~pp). In the primary
logistic GEE clustered on source publication, the system\,$\times$\,overlap
interaction against LIRICAL is significant for every system (odds ratios 9.8 to
24.2, all $p \le 1.3\times10^{-6}$; Supplementary Table~S16). On the probability
scale the GenoAgent interaction is $+0.382$ (CI $+0.228$ to $+0.537$;
\Cref{tab:did}). Composition does not explain it: although the overlap-absent subset is
\SI{14.5}{\percent} immunological against \SI{28.7}{\percent} overall, direct
standardisation preserves every shift's sign except the near-null multi-agent
baseline's, and enlarges LIRICAL's (\Cref{tab:did}, Std.).

\begin{table}[!htbp]
\centering
\caption{Descriptive difference-in-differences contrast: per-system top-1 on both overlap strata, the
shift with a publication-clustered \SI{95}{\percent} CI, the same shift after
direct standardisation to the full cohort's MONDO composition, and the
system\,$\times$\,overlap interaction against LIRICAL on the probability scale
(identity-link GEE clustered on source publication; every interaction has
$p \le 0.008$, and $p \le 1.3\times10^{-6}$ in the primary logistic GEE).
Every evaluated system that did not read the pinned HPO annotation release
(\texttt{phenotype.hpoa} or its derivative \texttt{genes\_to\_phenotype}) rises;
LIRICAL alone falls among the systems shown; the Resnik ranker (Cell~R), which reads \texttt{genes\_to\_phenotype}, also falls (\Cref{tab:centrepiece}). Shifts are computed from unrounded estimates and may
therefore differ by 0.1~pp from the difference of the two rounded stratum values
printed beside them.}
\label{tab:did}
\footnotesize
\begin{tabularx}{\textwidth}{@{}c L r r r l r r@{}}
\toprule
\textbf{Cell} & \textbf{System} & \textbf{Ovl-pres.} & \textbf{Ovl-abs.} &
\textbf{Shift} & \textbf{Shift CI (clustered)} & \textbf{Std.} &
\textbf{Int.\ vs M} \\
\midrule
M & LIRICAL   & 0.978 & 0.777 & $-20.1$~pp & ($-0.337$, $-0.088$) & $-0.229$ & --- \\
K & Exomiser  & 0.658 & 0.780 & $+12.3$~pp & ($-0.032$, $+0.252$) & $+0.105$ & $+0.324$ \\
D & Multi-agent baseline & 0.455 & 0.475 & $+2.0$~pp  & ($-0.100$, $+0.134$) & $-0.025$ & $+0.222$ \\
L & \mbox{+CE-rerank}     & 0.652 & 0.823 & $+17.0$~pp & ($+0.079$, $+0.255$) & $+0.168$ & $+0.372$ \\
S & \textbf{GenoAgent}   & 0.677 & 0.858 & $+18.1$~pp & ($+0.093$, $+0.263$) & $+0.175$ & $+0.382$ \\
O & LLM-only (no retr.)  & 0.454 & 0.667 & $+21.3$~pp & ($+0.041$, $+0.355$) & $+0.225$ & $+0.414$ \\
\bottomrule
\end{tabularx}
\end{table}

\subsubsection{Annotation density, not only exposure}
Overlap-present diseases may simply be better curated. Adjustment for $\log$ density with the
own-source-excluded covariate (Supplementary Section~S14) removes most of the
common rise of the systems that do not read the pinned annotation file
(GenoAgent $+0.166 \to +0.065$, $p = 0.12$) and none of LIRICAL's drop
($-0.166 \to -0.171$, $p = 4.5\times10^{-6}$); the GenoAgent-versus-LIRICAL
interaction survives with modest reduction ($+0.382 \to +0.304$,
$p = 3.3\times10^{-4}$). Because own-source exclusion is vacuous for overlap-absent cases only, the
adjusted coefficients are a sensitivity analysis, not an unbiased causal
adjustment.

\paragraph{Zero-density stratum}
For 173 of the 765 overlap-present cases (79 publications),
\texttt{phenotype.hpoa} holds no annotation for the causal disease from any
source other than the case's own publication. On this stratum every other system
falls heavily (GenoAgent 0.772 to 0.353, Exomiser 0.792 to 0.197), whereas
LIRICAL does not move (0.976 to 0.983, cluster-permutation $p = 0.96$). The
strata are not exchangeable, so the informative quantity is LIRICAL's flatness
(Supplementary Section~S15).

\paragraph{The phenotype-similarity floor and the construction bias}
Bare Resnik similarity (Cell~R) reaches 0.926 on the full cohort, above both
GenoAgent and Exomiser, and reproduces LIRICAL's overlap pattern (0.973 to 0.798,
a shift of $-0.175$ against LIRICAL's $-0.201$; \Cref{tab:centrepiece}), opposite
in sign to every system that does not read the curated annotations
(\Cref{tab:did}). This is consistent with the pattern arising
from consuming the pinned annotations rather than from any specific model. Full-cohort leaderboard positions on
this benchmark therefore cannot be read as capability rankings. Cell~R also
bounds the hard variant's construction bias: on the overlap-absent subset it
falls from 0.798 to 0.245 (median causal rank $1 \to 14$), and Exomiser's fall
(0.780 to 0.238) is indistinguishable from it, so the curated baselines'
hard-cohort weakness is substantially a property of the variant's construction.

\subsection{Cluster-robust inference revises the primary claims}
\label{sec:cluster}
The overlap-absent subset contains 282 cases but only 93 publications, one of
which contributes 35 (\Cref{tab:cluster}).

Under case-level analysis the primary endpoint reaches conventional significance:
GenoAgent's margin over Exomiser is $+0.078$ (242 versus 220 of 282; $p = 0.015$)
and over LIRICAL $+0.082$ (242 versus 219; $p = 0.014$). Clustered by
publication, neither remains significant ($p = 0.452$ and $p = 0.410$;
cluster-robust CIs $[-0.040, +0.235]$ and $[-0.051, +0.232]$). The attenuation is
highly concentrated: of the 22 net discordances favouring GenoAgent over
Exomiser, 20 arise from a single publication (PMID 30968594) supplying 20
\emph{CYP21A2} cases ranked correctly by GenoAgent and by none of the Exomiser
runs. At the publication level the mean net advantage is slightly negative
($-0.032$ versus Exomiser, $-0.034$ versus LIRICAL); paired
$t$ ($p = 0.51$) and Wilcoxon ($p = 0.49$) tests at that level agree. On the standard lists GenoAgent therefore
showed numerically higher top-1 accuracy, but superiority over either curated baseline was not established under publication-clustered inference. The LLM-only
control also recovered \emph{CYP21A2} in all 20 cases of that publication, so the
association is almost certainly parametric rather than retrieval-dependent
(Limitation~\ref{lim:param}; Supplementary Section~S19).

Two positive results remain robust under clustering. Retrieval and the agentic workflow add 19 points of top-1 accuracy over
the identical backbone ($+0.191$, clustered $p < 0.001$), a contrast that holds the
backbone's parametric knowledge constant.
GenoAgent also leads Exomiser on post-2020 cases ($+0.094$, Holm-adjusted
$p = 0.002$), where a curation lag would matter most.

Design weighting attenuates the margins further, because the neurological
stratum (\SI{67.3}{\percent} of the eligible pool) is a three-way tie at 0.780
on overlap-absent cases; only GenoAgent versus the LLM-only control survives
weighting ($+0.129$, CI $[+0.008, +0.339]$; Supplementary Table~S3).

\begin{table}[!htbp]
\centering
\caption{Every reported contrast under case-level and publication-clustered
inference. $\Delta$ is system~A $-$ system~B in top-1. \sig\ marks survival of Holm
correction within the contrast's family, computed on the clustered $p$-value.
Full multiplicity detail is Supplementary Table~S2.}
\label{tab:cluster}
\scriptsize
\begin{tabularx}{\textwidth}{@{}l L r r l r r@{}}
\toprule
\textbf{Subset} & \textbf{Contrast} & \textbf{$n$ (pub)} & \textbf{$\Delta$} &
\textbf{Clustered CI} & \textbf{$p$ case} & \textbf{$p$ clust.} \\
\midrule
\multicolumn{7}{@{}l}{\emph{Primary family --- standard cohort, overlap-absent}}\\
overlap-absent & S vs K (Exomiser) & 282 (93) & $+0.078$ & ($-0.040$, $+0.235$) & 0.015 & 0.452 \\
overlap-absent & S vs M (LIRICAL)  & 282 (93) & $+0.082$ & ($-0.051$, $+0.232$) & 0.014 & 0.410 \\
\midrule
\multicolumn{7}{@{}l}{\emph{Supportive families}}\\
full           & S vs K & 1047 (415) & $+0.035$ & ($-0.013$, $+0.090$) & 0.019 & 0.204 \\
post-2020      & S vs K & 446 (164)  & $+0.094$ & ($+0.041$, $+0.159$) & $6.6\times10^{-5}$ & 0.0008\sig \\
hard, ovl-abs. & S vs K & 282 (93) & $+0.152$ & ($+0.060$, $+0.261$) & $6\times10^{-6}$ & 0.0011\sig \\
hard, ovl-abs. & S vs M & 282 (93) & $+0.106$ & ($-0.023$, $+0.227$) & 0.0021 & 0.157 \\
\midrule
\multicolumn{7}{@{}l}{\emph{Mechanistic and descriptive contrasts (not corrected)}}\\
overlap-absent & S vs O (no retrieval) & 282 (93) & $+0.191$ & ($+0.105$, $+0.310$) & $<10^{-4}$ & 0.0001 \\
overlap-absent & S vs L (no LEA)       & 282 (93) & $+0.036$ & ($+0.013$, $+0.062$) & 0.006 & 0.013 \\
overlap-absent & M vs K                & 282 (93) & $-0.004$ & ($-0.062$, $+0.060$) & 1.000 & 1.000 \\
full           & L vs D (CE-rerank)    & 1047 (415) & $+0.238$ & ($+0.190$, $+0.286$) & $<10^{-4}$ & 0.0001 \\
pre-2020       & S vs K                & 601 (251)  & $-0.008$ & ($-0.080$, $+0.077$) & 0.723 & 0.919 \\
post-2020 $\times$ ovl-abs. & S vs M & 88 (18)    & $+0.080$ & ($-0.098$, $+0.184$) & 0.167 & 0.782 \\
\bottomrule
\end{tabularx}
\end{table}

\subsection{Difficulty, recency and robustness}
\label{sec:hard}
\paragraph{Hard cohort} Phenotype-similar distractors sharply
reduced every system's accuracy, including on identical overlap-absent cases (\Cref{tab:centrepiece}). Because the
variant's construction is biased against phenotype-similarity scorers, the
margins over Exomiser ($+0.152$, Holm-adjusted $p = 0.002$\sig) and LIRICAL ($+0.106$, $p = 0.157$) are
supportive, not load-bearing; the overlap pattern is preserved (Supplementary
Section~S10).

\paragraph{Recency} Exomiser's top-1 fell 37-pp from pre- to post-2020, the largest decline of any system (GenoAgent 27~pp); GenoAgent's post-2020 advantage over Exomiser ($+0.094$, Holm
$p = 0.002$\sig) contrasts with a pre-2020 difference of ($-0.008$): consistent with a
publication--curation lag, though not attributable to it
(Supplementary Section~S20).

\paragraph{Leave-one-paper-out} Removing every chunk of each case's own source
publication from retrieval left the overlap-absent result unchanged (0.858 in
both arms, 0 discordant cases; Supplementary Table~S4).

\paragraph{LLM family and prompt wording} As run, frontier LEA backends moved top-1 by up to 5.0~pp overall and 2.4~pp on the overlap-absent subset, and Qwen3-32B fell 15.4~pp, largely through unparseable output (Supplementary Table~S5); paraphrased prompts moved it by at most \PROMPTRANGEALL{}~pp (Supplementary Table~S6).

\subsection{Explanation quality and the triage question}
\label{sec:explain}
Rationale faithfulness predicted top-1 correctness (AUROC 0.743, clustered CI
$[0.618, 0.865]$, $n = 100$), a triage signal worth prospective evaluation;
self-reported confidence did not (AUROC 0.558; Supplementary Section~S7).

\section{Discussion}
\subsection{Principal findings}
\emph{First, annotation overlap is pervasive and was associated with substantial
changes in the apparent leaderboard, most notably for LIRICAL.} Overlap is
present in \SI{73.1}{\percent} of cases, and LIRICAL's apparent top-1 of 0.924
falls to 0.777 on the overlap-absent subset, where its full-cohort lead over Exomiser disappears ($\Delta = -0.004$). Because the
other systems rise there, the evidence is the system-by-overlap interaction: among the systems in \Cref{tab:did}, LIRICAL alone
moves against the common shift ($+0.382$ interaction, publication-clustered GEE
$p = 1.2\times10^{-6}$), an effect that survives composition standardisation and
density adjustment.

\emph{Second, the pattern is not explained by curation depth alone.} Curation
depth accounts for most of the common rise and none of LIRICAL's fall, a pattern
consistent with differential sensitivity to the indexed annotation resource,
although residual differences between the strata prevent a causal
interpretation.

\emph{Third, publication-clustered inference prevented an unsupported superiority
claim.} Case-level tests show GenoAgent outperforming both curated baselines on
the overlap-absent subset ($p = 0.015$, $0.014$); clustered inference does not
($p = 0.452$, $0.410$), because 20 of the 22 net overlap-absent discordances
against Exomiser come from one publication. GenoAgent therefore showed numerically higher top-1 accuracy on the standard lists, but superiority over either curated baseline was not established under publication-clustered inference. What survives is the
contribution over the identical backbone ($+0.191$), the post-2020 advantage
over Exomiser ($+0.094$\sig) and the hard-cohort margin ($+0.152$\sig). Beyond
rank~1 the curated tools lead (full-cohort top-10: Exomiser 0.859, GenoAgent
0.817; Supplementary Table~S13), so these data better support running both kinds
of tool than replacing either (Supplementary Section~S21).

\paragraph{A general lesson for benchmarks built from case reports}
On a benchmark transcribed from case reports, cases are nested within source publications, which constitute the clustering units for statistical inference: here \num{1047} cases within 415 publications, and 282 within 93 in the subset that carries the primary endpoint. Clinical AI benchmarks derived from published cases in other domains\cite{K1,K2} often draw a single case per publication; there the clustering argument does not apply, but the overlap question does whenever an evaluated system reads a resource curated from the literature, which makes it the more transferable of the two. Publication-level dependence must be accounted for whenever a benchmark draws multiple cases from the same source. The instruments
transfer: the flag needs only each case's source PMID and the publication
references of the resource a tool reads, and the clustered analyses need only the
source PMID. \Cref{tab:recs} sets out the resulting reporting practices, each
with the result that motivates it.

\begin{table}[!htbp]
\centering
\caption{Reporting practices for benchmarks built from published cases, each with
the result in this study that motivates it.}
\label{tab:recs}
\footnotesize
\begin{tabularx}{\textwidth}{@{}>{\raggedright\arraybackslash}p{0.27\textwidth} L@{}}
\toprule
\textbf{Practice} & \textbf{Motivating result in this study} \\
\midrule
Report source publications alongside cases, for every subset analysed &
\num{1047} cases from 415 publications; the primary subset is 282 cases from 93,
one of which contributes 35 \\
Cluster inference on source publication whenever publications contribute several cases; report case-level results alongside &
Primary margins $p = 0.015$ and $0.014$ case-level, $0.452$ and $0.410$ clustered
(\Cref{tab:cluster}) \\
Report how much each contrast depends on single publications &
20 of 22 net discordances against Exomiser come from one publication;
publication-level paired $t$ and Wilcoxon tests agree ($p = 0.51$, $0.49$) \\
Flag, per case, whether the source publication is cited by each knowledge
resource a system reads & Overlap in \SI{73.1}{\percent} of cases; LIRICAL 0.978
on overlap-present versus 0.777 on overlap-absent cases \\
Read overlap contrasts as a system-by-overlap interaction against systems that do
not read the resource & Every system not reading the annotation release rises on
overlap-absent cases, the LLM-only control by 21.3~pp; LIRICAL, which reads it, falls (\Cref{tab:did}), as does the Resnik ranker \\
Adjust for curation depth using a covariate that excludes the case's own source
& Adjustment removes most of the common rise and none of LIRICAL's fall
($-0.166 \rightarrow -0.171$) \\
Include a model-free phenotype-similarity floor & Resnik similarity alone reaches
0.926, the highest full-cohort top-1, and reproduces LIRICAL's overlap pattern \\
\bottomrule
\end{tabularx}
\end{table}

\subsection{Limitations}
\begin{enumerate}[leftmargin=1.5em,itemsep=0.15em]
  \item \label{lim:primary}\textbf{The primary endpoint does not reach
  significance under clustered inference.} The rank-1 margins over the curated
  baselines are driven by one publication; superiority of GenoAgent over the curated tools on the standard lists was therefore not established, although its top-1 accuracy was numerically higher.
  \item \label{lim:flag}\textbf{The overlap flag cannot fully separate exposure
  from curation depth.} Density is an imperfect proxy, and the flag indexes
  \texttt{phenotype.hpoa} only: a strong exposure proxy for LIRICAL, a weaker one
  for Exomiser, and blind to Qwen3-8B's parametric knowledge.
  \item \label{lim:param}\textbf{Leave-one-paper-out does not remove parametric
  contamination.} It removes the source publication from \emph{retrieval}, not
  from Qwen3-8B's \emph{weights}; the LLM-only control reaches 0.667 on the
  overlap-absent subset, and because overlap-absent diseases carry deeper
  independent curation (Supplementary Section~S14), removing curated-tool exposure
  may enrich for parametric familiarity. Training-time contamination was not
  audited. The defensible quantity is the $+0.191$ contribution over the
  identical backbone, not the 0.858 absolute score.
  \item \label{lim:closed}\textbf{The task is closed and uses no variant
  evidence.} The causal gene is always among the 50 candidates and no variant
  evidence was supplied, so the results estimate neither open-list or
  genome-wide performance nor Exomiser's intended variant-aware configuration.
  \item \label{lim:judge}\textbf{Rationale grounding rests on a single judge and
  a capped context.} RAGAS was scored against $\leq 20$ retrieved chunks per case
  whereas the LEA used 45, so the figures are lower bounds; no clinical reviewer
  rated the rationales.
  \item \label{lim:hard}\textbf{The hard variant is biased against
  phenotype-similarity scorers by construction.} The crossed
  post-2020~$\times$~overlap-absent cell (88 cases, 18 publications) is a
  qualitative probe only.
  \item \label{lim:scope}\textbf{Scope.} This is a single retrospective cohort of
  previously published nuclear single-gene cases, retrieved against an
  overwhelmingly English-language corpus, with no
  prospective or clinical validation and no head-to-head against DeepRare; the
  use scenarios suggested by the results are untested hypotheses (Supplementary
  Section~S21).
\end{enumerate}

\section{Conclusion}
On the GA4GH Phenopacket Store, annotation overlap was strongly associated with
comparative performance, most of all for LIRICAL, which reads the overlapping
resource, and the \num{1047} cases were nested within 415 source publications, which constitute the clustering units for statistical inference. Both change the conclusions a standard analysis would draw:
the leading curated tool's advantage disappeared on overlap-absent cases, and the
language-model system's apparent superiority over curated tools rested on one
publication, although on those cases retrieval and the agentic workflow added 19
points over the same model. Benchmarks built from published cases should report
knowledge-source overlap and, whenever publications contribute several cases, the number of source publications and uncertainty clustered on source publication (\Cref{tab:recs}). With a closed candidate set
of previously published cases, these results establish benchmark performance,
not clinical utility.

\section{Funding}
J.A. held a Santander Scholarship for Predoctoral Research 2025 (Beca
Santander---Ayuda Econ\'omica para Personal Investigador Predoctoral 2025),
awarded by Santander Open Academy, which supported the initial phase of this work.
The funder had no role in study design, data collection, analysis or
interpretation, the decision to publish, or manuscript preparation. The first
author provided the compute (one NVIDIA RTX~5090 workstation) and self-funded the
\$117.82 of evaluation-only cloud spend.
No commercial AI or biomedical-AI vendor funded or influenced the design, execution or reporting of the study.

\section{Author contributions}
J.A.: Conceptualization, Methodology, Software, Formal analysis, Investigation,
Data curation, Validation, Visualization, Funding acquisition, Writing ---
original draft. H.E.-M.: Supervision, Conceptualization, Writing --- review \&
editing. V.Y.: Supervision, Conceptualization, Writing --- review \& editing. All
authors read and approved the submitted version.

\section{Conflicts of interest}
The authors declare no competing interests.

\section{Ethics}
This secondary analysis used only previously published, de-identified case data from the GA4GH Phenopacket Store v0.1.26 (CC~BY~4.0);\cite{r14} no new patient data were collected and no participant was contacted. The Universidad Europea Research Committee approved the project (reference CI 2026-1049; 18 May 2026) and determined that Research Ethics Committee review was not required. There was no patient or public involvement; consent for publication is not applicable.

\section{Data availability}
All code is at \url{https://github.com/Jangulo7/geno_agent} under AGPL-3.0-or-later
and archived on Zenodo (release v1.9, DOI \doi{10.5281/zenodo.24664266}; all
versions, DOI \doi{10.5281/zenodo.22182322}),\cite{d4} together with
per-case results for every cell, the ablation and judge outputs, the frozen
evaluation manifest, and the machine-readable file behind
every reported number (Supplementary Table~S12).

Both benchmark cohorts are citable CC~BY~4.0 Figshare Datasets---standard
($n = \num{1047}$, DOI \doi{10.6084/m9.figshare.32814449}) and its case-paired
phenotype-similar hard variant (DOI
\doi{10.6084/m9.figshare.32816468})\cite{d1,d2}---each carrying MLCommons
Croissant~1.0 metadata documenting the overlap confound and case clustering.

The \num{52777395}-chunk Qdrant index (323~GB of mixed-licence text) is not
deposited; its deterministic build recipe is deposited (DOI
\doi{10.6084/m9.figshare.32814491}).\cite{d3} A rebuild is verifiable against the published fingerprint, though not byte-identical.\cite{r42}

Pinned input versions are listed in Supplementary Section~S12.

\section{Acknowledgements}
We thank the Monarch Initiative for the GA4GH Phenopacket Store, the Jackson
Laboratory for LIRICAL and the HPO, the Exomiser team, NCBI for the PubMed Central
Open Access Subset, and the open-source ecosystem (Qdrant, vLLM,
LangChain/LangGraph, fastembed, sentence-transformers, RAGAS, pronto); and the
rare-disease patient community whose published cases underpin every rare-disease
prioritisation benchmark, including this one. Claude (Anthropic) was used to improve manuscript language and to assist with code review and consistency checks; the authors reviewed all content and take full responsibility for it.

\clearpage


\section*{Supplementary material}

# Supplementary Material

## Annotation overlap and publication-level dependence in rare-disease gene-prioritisation benchmarks: an evaluation framework applied to a retrieval-augmented language-model system


Johanna Angulo

Hector Espinos-Morato

Víctor Yeste


13 December 2026

This file contains material referenced by number from the main manuscript. Tables and figures carry the number of the section that contains them: Supplementary Table S5 is the table in Section S5, and Section S7 holds both Table S7 and Figure S7. Every value is reproducible from the artefacts listed in Section S12.

**P1** denotes the companion resource paper, which defines and releases the cohort, the annotation-overlap flag, the candidate lists and the index build recipe: Angulo J, Espinos-Morato H, Yeste V. An annotation-overlap-flagged rare-disease gene-prioritisation benchmark and PMC index recipe [preprint]. *bioRxiv* 2026. `10.64898/2026.08.30.748028`.

## Contents

# S1 Completed TRIPOD-LLM checklist

The study is reported in accordance with TRIPOD-LLM (Gallifant et al., *Nat Med* 2025;31(1):60–69; doi:10.1038/s41591-024-03425-5). The completed item-by-item checklist is Table S1 below; a machine-readable copy is archived at the code DOI `10.5281/zenodo.24664266` (Zenodo, release v1.9) as `reports/p2_revision/tripod_llm_checklist.csv`.

**Study-class tags:** E (LLM evaluation), H (healthcare), IR (information retrieval). Not applicable: M, D, QA, SS, MT, DG, C, OF. **Status legend:** ✓ Addressed △ Partial × Pending – Not applicable.

Table S1: TRIPOD-LLM per-item compliance, mapped to the manuscript location addressing each item.

| # | Item (TRIPOD-LLM) | Status | Manuscript location / rationale |
|---|---|:---:|---|
| **Title and abstract** | | | |
| 1 | Title identifies study as LLM evaluation, task, target population, outcome | ✓ | §Title (identifies an LLM evaluation: “…applied to a retrieval-augmented language-model system”) |
| 2 | Structured abstract | ✓ | §Abstract (Objective / Materials and Methods / Results / Discussion / Conclusion) |
| **Introduction** | | | |
| 3a | Background and clinical-use-case rationale | ✓ | §Introduction + §Background and Significance (rare-disease burden; publication–curation lag; leakage/circularity; RAG and agentic systems) |
| 3b | Target population and intended use (incl. intended users) | ✓ | §Limitations (item 7) + Supplementary Section S21 (hypothetical decision-support scenarios; no clinical validation) |

*continued on next page*

| # | Item (TRIPOD-LLM) | Status | Manuscript location / rationale |
|---|---|---|---|
| 4 | Study objectives (evaluation vs development) | ✓ | §Introduction (objective paragraph) + Methods §Scope of the claims |
| **Methods — Data** | | | |
| 5a | Data sources (training / tuning / evaluation, separately) | ✓ | Methods §Cohort and candidate lists + §Index construction and prompt design + Supplementary Section S17 |
| 5b | Data-point distribution and dataset descriptors | ✓ | Methods §Cohort and candidate lists (strata, candidate-list design); Results §Overall evaluation (Table 1; Table S13) |
| 5c | Date range of training and evaluation text | ✓ | Methods §Cohort and candidate lists (source PMIDs 1988–2025) + §Index construction and prompt design (PMC OA to 2026-05) + Supplementary Section S17; pinned versions in §Data availability |
| 5d | Preprocessing and quality checking | ✓ | Methods §Cohort and candidate lists (4-criterion filter; Supplementary Section S9) + §Index construction and prompt design + Supplementary Section S17 (512-token chunking, 50-token overlap; PubMedBERT tokeniser) |
| 5e | Missing / imbalanced data | ✓ | Methods §Cohort and candidate lists (exclusion cascade) + §Comparator systems + Supplementary Sections S17–S18 (tolerant parser; formatting failures recorded, not scored as rankings; Cell O unrecoverable replies, 8 of 1,047) + Supplementary Table S5 (JSON refusals) |
| **Methods — LLM (analytical and output)** | | | |
| 6a | LLM name, version, last training date | ✓ | Methods §Comparator systems, Cell S (Qwen3-8B; vLLM 0.20.1; ablation models + GPT-4o judge) |
| 6b | LLM development process (architecture, training, alignment) | – | Not applicable — evaluation study, no fine-tuning |
| 6c | Prompt and inference settings (seed, temperature, etc.) | ✓ | Methods §Index construction and prompt design (single pass, temperature 0, seed 42) + Supplementary Section S17 (vLLM 0.20.1); §Data availability |
| 6d | Initial vs post-processed LLM output | ✓ | Methods §Comparator systems, Cell S + Supplementary Section S17 (LEA JSON contract + tolerant parser + CE-rerank fallback) |
| 6e | Classification thresholds | – | Not applicable — ranking task, not threshold classification |
| 7a | Output quality metrics (consistency, accuracy, errors) | ✓ | Methods §Metrics and statistical inference; Results §Explanation quality and the triage question (rationale faithfulness, LEA fallback rate) + Supplementary Table S7 |
| 7b | Outcome metrics’ deployment relevance + correlation to human eval | ✓ | Results §Explanation quality and the triage question (faithfulness AUROC 0.74/0.73 for top-1 correctness); §Limitations (item 5) |
| 7c | Outcome definition, prediction code, inference dates | ✓ | Methods §Metrics and statistical inference + §Index construction and prompt design + Supplementary Section S17; §Data availability (code DOI, pinned inputs) |

*continued on next page*

| # | Item (TRIPOD-LLM) | Status | Manuscript location / rationale |
|---|---|---|---|
| 7d | Subjective assessor qualifications | – | Not applicable — objective outcome (causal-gene rank), gold standard from Phenopacket Store |
| 7e | Performance comparison to other systems | ✓ | §Results (Tables 1–3) + §Discussion; Supplementary Tables S2–S7 |
| **Methods — Annotation** | | | |
| 8 | Annotation process | – | Not applicable — pre-curated Phenopacket Store cases; no annotation performed |
| **Methods — Prompting** | | | |
| 9a | Prompt design / curation / selection process | ✓ | Methods §Index construction and prompt design + Supplementary Section S17 (single pass; no A/B; no exemplars; no chain-of-thought) + Supplementary Table S6 |
| 9b | Data used to develop prompts | ✓ | Methods §Index construction and prompt design + Supplementary Section S17 (no cohort or ablation case used to tune) |
| **Methods — Other** | | | |
| 10 | Summarisation preprocessing | – | Not applicable — ranking task, not summarisation |
| 11 | Instruction tuning / alignment | – | Not applicable — no fine-tuning |
| 12 | Compute reporting | ✓ | Methods §Stratification, judging and ablations (compute) + Supplementary Table S11 (1× RTX 5090) |
| 13 | Ethics approval / IRB | ✓ | §Declarations §Ethics — project approved by the Universidad Europea Research Committee (ref. CI 2026-1049; resolution of 18 May 2026, letter of 21 May 2026), which determined that referral to the Research Ethics Committee was not required |
| **Methods — Open science** | | | |
| 14a | Funding source | ✓ | §Funding (Santander Scholarship for Predoctoral Research 2025 held by J.A., awarded by Santander Open Academy) |
| 14b | Conflicts of interest | ✓ | §Conflicts of interest (none) |
| 14c | Study-protocol availability | ✓ | §Data availability (public repository + protocol documentation) |
| 14d | Study registration | ✓ | §Ethics (explicit no-registration statement) |
| 14e | Data availability | ✓ | §Data availability — Phenopacket Store v0.1.26, PMC OA; benchmark cohorts DOI 10.6084/m9.figshare.32814449 (standard) and 10.6084/m9.figshare.32816468 (hard) with Croissant 1.0+RAI; per-case results in the Zenodo code archive DOI 10.5281/zenodo.22182322 |
| 14f | Code availability | ✓ | §Data availability — github.com/Jangulo7/geno_agent (AGPL-3.0-or-later), archived on Zenodo (DOI 10.5281/zenodo.22182322) |
| **Methods — Patient and public involvement** | | | |
| 15 | Patient and public involvement | ✓ | §Ethics (explicit no-PPI statement) |
| **Results** | | | |
| 16a | Patient / text flow through study | ✓ | Methods §Cohort and candidate lists + Supplementary Section S9 (screening, eligibility and exclusion counts); the CONSORT-style flow diagram is Figure 1 of the companion data descriptor (P1) |

*continued on next page*

| # | Item (TRIPOD-LLM) | Status | Manuscript location / rationale |
|---|---|---|---|
| 16b | Patient characteristics | ✓ | Methods §Cohort and candidate lists (MONDO strata, causal-gene ascertainment); Supplementary Table S9 |
| 16c | Distribution comparison (development vs evaluation) | – | Not applicable — evaluation-only study, no development split |
| 16d | $n$ per analysis | ✓ | Results throughout (full 1,047; overlap-absent 282; recency 601/446; ablation 300; RAGAS 600; DeepEval 100) |
| 17 | Performance reporting | ✓ | §Results (Tables 1–3); Supplementary Tables S2–S7 |
| 18 | LLM updating | – | Not applicable — no LLM updating performed |
| **Discussion** | | | |
| 19a | Interpretation of results | ✓ | §Principal findings (incl. the methodological lesson) + Supplementary Section S20 (recency) |
| 19b | Limitations | ✓ | §Limitations (7 numbered items) |
| 19c | Known data challenges (fairness, representation) | ✓ | §Limitations (item 7) + Supplementary Section S21 (generalisability) |
| 19d | Intended use, end-user, autonomy level | ✓ | §Limitations (item 7) + Supplementary Section S21 (hypothetical decision support, not autonomous) |
| 19e | Handling of poor-quality input | ✓ | Methods §Comparator systems + Supplementary Sections S17–S18 (tolerant parser; seeded no-signal fallback; formatting failures recorded, not scored as rankings) |
| 19f | User-interaction requirements / expertise | ✓ | §Limitations (item 7) + Supplementary Section S21 (hypothetical use scenarios; expert review of shortlists) |
| 19g | Future research directions | ✓ | §Discussion (closing paragraph) + Supplementary Section S21 (future work) |

**Summary.**

| Status | Count | % of total | % of applicable |
|---|---|---|---|
| ✓ Addressed | 39 | 83% | 100% |
| △ Partial | 0 | 0% | 0% |
| × Pending | 0 | 0% | 0% |
| – Not applicable | 8 | 17% | — |
| **Total** | **47** | **100%** | **39 applicable** |

Every applicable item is addressed: no item is △ Partial or × Pending. Item 13 (ethics approval) is satisfied by the Universidad Europea Research Committee's approval of the project (reference CI 2026-1049; resolution of 18 May 2026, letter of 21 May 2026), which determined that referral to the Research Ethics Committee was not required, as cited in the Ethics statement; the letter itself is held by the authors.

# S2 Analysis specification and multiplicity correction

## S2.1 Order of specification

The primary endpoint was top-1 superiority of Cell S over each curated baseline on the overlap-absent subset, a family of two tests. The overlap analysis was motivated by an anomalous initial LIRICAL result (full-cohort top-1 0.924, commit `5df44fa`, 2026-05-17) and specified before the annotation-overlap flag was derived. The same evening, a version-controlled analysis plan (commit `8ebf6f4`) fixed the flag definition; directional expectations for LIRICAL, Exomiser and GenoAgent; and the overlap-absent contrasts of GenoAgent against each curated tool and of the two tools against each other. The flag was computed and the stratified analysis run six days later (commit `308fb2e`, 2026-05-23). The plan was written after full-cohort results for every system were known. The designation of the two GenoAgent contrasts as the primary family, the multiplicity correction and publication-level clustering were added afterwards. The analysis was not preregistered and should therefore be interpreted as retrospectively specified.

## S2.2 Multiplicity correction under both inference models

Three families were corrected separately: (i) the primary family, the two overlap-absent top-1 contrasts of Cell S against each curated baseline, both listed in the version-controlled analysis plan (commit `8ebf6f4`, 2026-05-17) before the overlap flag was computed but designated as the primary family only later, so the analysis is retrospectively specified; (ii) a supportive family holding the full-cohort and post-2020 S-vs-Exomiser contrasts; and (iii) the hard-cohort contrasts, which could not have belonged to the primary family because the hard variant did not exist when that family was fixed (built at commit `8b8f76a`, 2026-06-28). Corrections are computed on the *clustered* $p$-value, never the case-level one.

Table S2: Every test in the three families under *both* inference models, so the effect of respecting the clustering of cases within source publications is visible test by test rather than asserted. $n$ (pub) is cases (unique source publications); $\Delta$ is GenoAgent − comparator in top-1 accuracy; $^\star$ marks survival of Holm correction at $\alpha = 0.05$ within the family. Both corrections are shown on both inference models. Rows generated from `wp4_cluster_inference.json` by `scripts/eval/revision/render_supp_tables.py -fragments`.

| | | | **Case-level** | | | **Publication-clustered** | | |
| --- | --- | --- | --- | --- | --- | --- | --- | --- |
| **Contrast** | $n$ **(pub)** | $\Delta$ | **raw** $p$ | **Holm** | **BH** | **raw** $p$ | **Holm** | **BH** |
| **Primary family — GenoAgent vs each curated baseline, overlap-absent** | | | | | | | | |
| S vs K (Exomiser), overlap-absent | 282 (93) | +0.078 | 0.0154 | $0.028^\star$ | 0.0154 | 0.4518 | 0.8203 | 0.4518 |
| S vs M (LIRICAL), overlap-absent | 282 (93) | +0.082 | 0.014 | $0.028^\star$ | 0.0154 | 0.4102 | 0.8203 | 0.4518 |
| **Supportive family — full-cohort and post-2020 GenoAgent vs Exomiser** | | | | | | | | |
| S vs K (Exomiser), full cohort | 1047 (415) | +0.035 | 0.0187 | $0.0187^\star$ | 0.0187 | 0.2041 | 0.2041 | 0.2041 |
| S vs K (Exomiser), post-2020 | 446 (164) | +0.094 | $< 10^{-4}$ | $0.00013^\star$ | 0.00013 | 0.0008 | $0.0016^\star$ | 0.0016 |
| **Supportive family — hard cohort, overlap-absent** | | | | | | | | |
| S vs K (Exomiser), overlap-absent | 282 (93) | +0.152 | $< 10^{-4}$ | $< 10^{-4\star}$ | $< 10^{-4}$ | 0.0011 | $0.0022^\star$ | 0.0022 |
| S vs M (LIRICAL), overlap-absent | 282 (93) | +0.106 | 0.0021 | $0.0021^\star$ | 0.0021 | 0.1574 | 0.1574 | 0.1574 |

The primary family is significant at case level and not under clustered inference; the manuscript

reports the clustered result as authoritative and states that GenoAgent showed numerically higher top-1 accuracy on the standard candidate lists, but that superiority over either curated baseline was not established under publication-clustered inference. Both supportive families retain a Holm-significant contrast against Exomiser under clustering—post-2020 sources, and the hard cohort—and the mechanistic contrast against the LLM-only no-retrieval control is unaffected by the choice of inference model.

# S3 Design-weighted estimates

The four MONDO strata were sampled at very different rates (from 77 % of the eligible immunological pool down to 8.0 % of the neurological pool), so an unweighted cohort mean estimates a quantity defined by the sampling design rather than by the eligible population, which is 67.3 % neurological. Horvitz–Thompson estimates (Horvitz & Thompson, *J Am Stat Assoc* 1952) use P1's released inclusion probabilities (design weights 1.86 developmental / 1.30 immunological / 2.69 metabolic / 12.58 neurological) with publication-clustered CIs. The neurological inclusion probability uses the 250 cases drawn, not the 247 retained: the three removed afterwards had non-coding causal genes and were excluded independently of the draw, so they are analytic exclusions rather than part of the sampling design (Section S9).

Table S3: Design-weighted estimates for the eligible population. *Panel A*: top-1 for every system on every subset, unweighted (which describes the sampled cohort) and Horvitz–Thompson design-weighted (which describes the eligible population) with a publication-clustered bootstrap interval (10 000 resamples, seed 42); *shift* is design-weighted − unweighted. *Panel B*: paired differences on the same bootstrap, computed from unrounded estimates and so occasionally differing by 0.001 from the difference of the rounded values printed in Panel A. Weighting attenuates GenoAgent's margins over both curated baselines on the overlap-absent subset (Exomiser $+0.078 \rightarrow +0.045$, LIRICAL $+0.082 \rightarrow +0.049$), with both intervals including zero—the pattern expected if those margins are carried by strata the design over-sampled—while the contrast against the LLM-only no-retrieval control survives weighting. An equal-weight sensitivity analysis is retained in `wp5_design_weighted.json`. Rows generated from that file by `scripts/eval/revision/render_supp_tables.py -fragments`.

**Panel A. Unweighted versus design-weighted top-1.**

| System | Unweighted | Design-weighted | 95% CI (clustered) | Shift |
|---|---:|---:|---:|---:|
| **Full cohort** ($n = 1047$) | | | | |
| K — Exomiser (HPO-only) | 0.691 | 0.604 | (0.526, 0.675) | −0.087 |
| M — LIRICAL (HPO-only) | 0.924 | 0.906 | (0.854, 0.956) | −0.018 |
| D — Multi-agent baseline | 0.460 | 0.451 | (0.375, 0.520) | −0.009 |
| L — + CE-rerank (inside) | 0.698 | 0.615 | (0.531, 0.692) | −0.083 |
| S — **GenoAgent** | 0.726 | 0.636 | (0.554, 0.711) | −0.090 |
| N — RRF ensemble (M+S) | 0.776 | 0.722 | (0.646, 0.788) | −0.053 |
| O — LLM-only (no retrieval) | 0.511 | 0.429 | (0.310, 0.552) | −0.082 |
| **Overlap-present** ($n = 765$) | | | | |
| K — Exomiser (HPO-only) | 0.658 | 0.544 | (0.460, 0.624) | −0.114 |
| M — LIRICAL (HPO-only) | 0.978 | 0.954 | (0.918, 0.983) | −0.024 |
| D — Multi-agent baseline | 0.455 | 0.413 | (0.333, 0.493) | −0.042 |
| L — + CE-rerank (inside) | 0.652 | 0.550 | (0.471, 0.626) | −0.103 |
| S — **GenoAgent** | 0.677 | 0.572 | (0.494, 0.646) | −0.106 |
| N — RRF ensemble (M+S) | 0.748 | 0.671 | (0.596, 0.744) | −0.076 |
| O — LLM-only (no retrieval) | 0.454 | 0.336 | (0.252, 0.424) | −0.117 |
| **Overlap-absent** ($n = 282$) | | | | |
| K — Exomiser (HPO-only) | 0.780 | 0.774 | (0.637, 0.855) | −0.006 |
| M — LIRICAL (HPO-only) | 0.777 | 0.771 | (0.670, 0.909) | −0.006 |
| D — Multi-agent baseline | 0.475 | 0.560 | (0.412, 0.629) | +0.085 |
| L — + CE-rerank (inside) | 0.823 | 0.801 | (0.657, 0.868) | −0.022 |
| S — **GenoAgent** | 0.858 | 0.819 | (0.673, 0.881) | −0.039 |
| N — RRF ensemble (M+S) | 0.851 | 0.868 | (0.741, 0.923) | +0.017 |
| O — LLM-only (no retrieval) | 0.667 | 0.690 | (0.404, 0.852) | +0.024 |

**Panel B. Paired differences, unweighted versus design-weighted.**

| | | Unweighted | | Design-weighted | | |
|---|---|---:|---:|---:|---:|:---:|
| **Contrast** | **Subset** | $\Delta$ | **95% CI** | $\Delta$ | **95% CI** | **CI excl. 0** |
| S vs K | Full cohort | +0.035 | (-0.013, +0.090) | +0.032 | (-0.020, +0.084) | no |
| S vs K | Overlap-present | +0.020 | (-0.025, +0.066) | +0.028 | (-0.028, +0.086) | no |
| S vs K | Overlap-absent | +0.078 | (-0.040, +0.235) | +0.045 | (-0.116, +0.161) | no |
| S vs M | Full cohort | −0.198 | (-0.267, -0.130) | −0.270 | (-0.379, -0.161) | yes |
| S vs M | Overlap-present | −0.301 | (-0.366, -0.243) | −0.382 | (-0.461, -0.307) | yes |
| S vs M | Overlap-absent | +0.082 | (-0.051, +0.232) | +0.049 | (-0.179, +0.173) | no |
| S vs O | Full cohort | +0.215 | (+0.163, +0.273) | +0.208 | (+0.135, +0.284) | yes |
| S vs O | Overlap-present | +0.224 | (+0.162, +0.291) | +0.235 | (+0.170, +0.304) | yes |
| S vs O | Overlap-absent | +0.191 | (+0.105, +0.310) | +0.129 | (+0.008, +0.339) | yes |
| M vs K | Full cohort | +0.233 | (+0.180, +0.293) | +0.302 | (+0.204, +0.400) | yes |
| M vs K | Overlap-present | +0.320 | (+0.257, +0.390) | +0.410 | (+0.334, +0.488) | yes |
| M vs K | Overlap-absent | −0.004 | (-0.062, +0.060) | −0.004 | (-0.093, +0.150) | no |

# S4 Leave-one-paper-out

Because GenoAgent retrieves from PMC OA—which contains the case reports the cases were transcribed from—two arms were run differing only in retrieval, the second removing every chunk whose PMC payload PMID equals the case's source PMID. The source paper rarely reaches the point of decision: it entered the causal gene's reranked evidence pool in 11.7 % of cases and was the top-ranked chunk for that gene in 1.4 %.

The result that matters for the primary comparison is the last row of Table S4: on the overlap-absent subset the two arms are *identical*, with zero discordant cases. The entire LOPO effect falls on overlap-present cases, which are excluded from the primary endpoint by construction. Note the limitation stated in the main text: LOPO removes the source publication from *retrieval*, not from the backbone's *weights*.

Table S4: Leave-one-paper-out (LOPO) vs. control (GenoAgent Cell S against itself, $n = 1047$, seed 42). $\Delta$ is LOPO − control (negative = top-1 lost when the case's own source publication is withheld from retrieval). The entire effect is confined to the overlap-present subset. Note that the control arm is an independent re-execution of Cell S and differs from the published Cell S run by one case at overlap-absent top-5.

| **Cohort** | $n$ | **Control top-1** | **LOPO top-1** | $\Delta$ | **Discordant (ctrl/LOPO)** | **McNemar** $p$ |
|---|---|---|---|---|---|---|
| Full | 1047 | 0.726 | 0.711 | $-0.015$ | 16 / 0 | $3 \times 10^{-5}$ |
| Overlap-present | 765 | 0.677 | 0.656 | $-0.021$ | 16 / 0 | $3 \times 10^{-5}$ |
| Overlap-absent | 282 | **0.858** | **0.858** | 0.000 | 0 / 0 | 1.000 |

# S5 LLM-family ablation

Rows 1–4 of Table S5 swap only the LEA backend; retrieval, rerank and chunk selection are held constant, so the comparison isolates the model. Both an as-run and an error-excluded column are given because a model that fails to emit parseable JSON is indistinguishable from one that ranks badly if only the as-run figure is quoted: the as-run column measures *deployability*, the error-excluded column *capability*. Qwen3-32B is the case in point—66 of 300 cases returned no parseable ranking, 63 of them a self-reported refusal, yet on the 234 cases where it did rank it is statistically indistinguishable from the production 8B model. Scaling within the family did not improve ranking quality and substantially degraded output-contract compliance.

The final row is not a backend swap: it is the LLM-only no-retrieval control, the same Qwen3-8B backbone with retrieval and the agentic scaffold *removed*. It is the quantity the main text treats as defensible, because parametric knowledge is held constant by construction.

Table S5: LLM-family ablation ($n = 300$ subset; $n = 84$ overlap-absent within it), reported both as run and excluding cases with no parseable ranking. Cost is evaluation-only cloud spend for that row. The “no ranking” column counts cases on this 300-case subset and is not comparable with the 0.8 % unrecoverable rate reported in Section S18, which is over the full 1047-case Cell O run.

| | **Overall top-1** | | **Overlap-absent top-1** | | | |
|---|---|---|---|---|---|---|
| **Model** | **as run** | **err.-excl.** | **as run** | **err.-excl.** | **No ranking** | **Cost** |
| Qwen3-8B (production) | 0.717 | — | 0.869 | — | — | $0.00 |
| Claude Sonnet 4.6 | 0.767 | 0.813 | 0.893 | 0.915 | 22 / 300 | $19.95 |
| DeepSeek-V3-0324 | 0.737 | 0.742 | 0.881 | 0.881 | 2 / 300 | $1.05 |
| Qwen3-32B-Instruct | 0.563 | 0.722 | 0.679 | 0.838 | 66 / 300 | $0.42 |
| Qwen3-8B (LLM-only, no retrieval) | 0.493 | — | 0.667 | — | 5 / 300 | $0.00 |

# S6 Prompt-sensitivity replay

The LEA stage was replayed on a MONDO-stratified subsample ($n = 152$, 38 per category, seed 42) against two paraphrased instruction prompts, reusing the cached retrieval, rerank and evidence so that evidence, candidates and decoding are bit-identical and only the instruction wording differs. All three variants demand the identical JSON output contract. The production prompt was replayed through the same harness as a control on the serving stack and reproduced the published ranking on **152 of 152 cases**, so the comparison isolates wording rather than serving-stack drift. Across variants top-1 moved by 3.3 pp overall and 4.8 pp on the overlap-absent subset, with no unparseable response in 456 generations.

Table S6: Prompt-sensitivity replay of the LEA stage ($n = 152$, 38 per MONDO category, seed 42). Retrieval, rerank, evidence and decoding are bit-identical across variants; only the instruction wording differs. Produced by `scripts/eval/revision/prompt_sensitivity.py` (`reports/p2_revision/wp8d_prompt_sensitivity.json`).

| **Prompt variant** | **Overall top-1** | **Overlap-absent top-1** | **No parseable ranking** | **Agreement with published run** |
|---|---|---|---|---|
| Production prompt (replayed) | 0.664 | 0.762 ($n = 42$) | 0 / 152 | 1.000 |
| Paraphrase A | 0.684 | 0.786 ($n = 42$) | 0 / 152 | 0.980 |
| Paraphrase B | 0.651 | 0.738 ($n = 42$) | 0 / 152 | 0.987 |
| **Range across variants** | **3.3 pp** | **4.8 pp** | — | — |

# S7 Judge-run provenance and faithfulness as a triage signal

GenoAgent alone produces evidence-traceable rationales: 81.5 % of full-cohort cases carried a substantive rationale for the causal gene (94.0 % overlap-absent), with 2.81 unique PMC citations per top-1 gene on average. The committed rank-1 rationale has faithfulness 0.480 (CI 0.424–0.533), and faithfulness predicts top-1 correctness with AUROC 0.743 (clustered CI $[0.618, 0.865]$, $n = 100$)—a triage signal worth prospective evaluation, not a deployable decision rule. Self-reported confidence does not discriminate (AUROC 0.558), and the routing rule built on it is withdrawn (this section and Section S8).

The four judge runs differ in framing and in the unit scored and are therefore reported separately rather than pooled. The distinction matters: the committed rank-1 rationale and the full response over all fifteen ranked genes are not comparable quantities, because the full response contains deliberate “no direct evidence” abstentions for non-causal candidates, which a claim-level faithfulness judge counts as unsupported claims. The full-response figures are therefore conservative lower bounds, not estimates of rationale quality.

Table S7: Judge-run provenance. All runs use `gpt-4o-2024-08-06` at temperature 0 — a different model family from the system under test — on MONDO-stratified subsamples (seed 42) under an identical $\leq 20$-chunk context cap. CIs are publication-clustered bootstrap (10 000 resamples). Produced by `scripts/eval/revision/judge_provenance.py` (`reports/p2_revision/wp8_judge_provenance.json`).

| **Run** | $n$ | **Unit scored** | **Faithfulness** | **95% CI** | **Ctx. prec.** |
|---|---|---|---|---|---|
| Standard, rank-1 only | 100 | rank-1 rationale | 0.480 | (0.424, 0.533) | — |
| Standard, full | 600 | all ranked genes | 0.286 | (0.258, 0.313) | 0.650 |
| Hard, rank-1 only | 100 | rank-1 rationale | 0.507 | (0.455, 0.558) | — |
| Hard, full | 599 | all ranked genes | 0.211 | (0.200, 0.224) | 0.308 |

Faithfulness predicts top-1 correctness at AUROC 0.743 (clustered CI $[0.618, 0.865]$, $n = 100$) on the rank-1 run and 0.731 (CI $[0.681, 0.781]$, $n = 600$) on the full-response run; cases above a median split are 86.4 % top-1 correct against 52.9 % below (precision 0.86, recall 0.76). This is moderate discrimination, consistent with a triage signal worth prospective evaluation and not with a deployable decision rule. The model’s own `aggregate_confidence` is not a substitute: its distribution is sharply bimodal (mean 0.938, median 0.95), 98.4 % of cases sit at or above 0.8, every threshold from 0.5 to 0.9 selects the same 1.6 % of cases, and its AUROC for top-1 correctness is 0.558. The routing rule built on it is withdrawn.

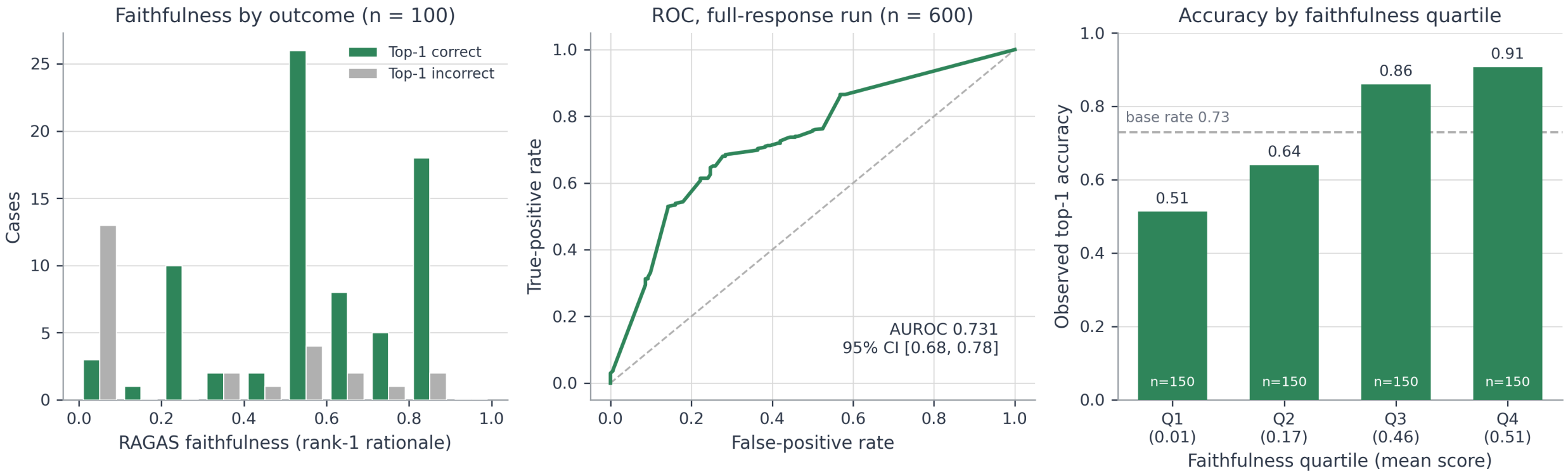


Figure S7: Rationale faithfulness versus top-1 correctness (RAGAS, `gpt-4o-2024-08-06`). Left: faithfulness by outcome on the rank-1 run ($n = 100$). Centre: ROC on the full-response run ($n = 600$; AUROC 0.731). Right: observed accuracy by faithfulness quartile against the cohort base rate.

## S8 Note: the second judge framework, and why it is not reported

DeepEval's HallucinationMetric was evaluated and is not reported as a result, because it does not discriminate on this task shape. It scores the proportion of supplied contexts that a response contradicts. An LEA response, however, ranks 15 candidates against a *shared* evidence pool capped at 20 chunks, so most chunks concern genes other than the one a given claim is about and are counted as contradicted regardless of grounding. The failure is therefore structural rather than a property of the system under test.

Empirically the per-case distribution is degenerate on the standard cohort (median 0.067, IQR 0.062–0.067) and bimodal on the hard cohort, and it predicts top-1 correctness at chance (AUROC 0.512). We record this here rather than omitting it, because a reader choosing a grounding judge for a ranking task with a shared context pool should know the mismatch exists before spending on it.

## S9 Cohort sampling and candidate-list construction

Screening 9588 Phenopacket Store v0.1.26 phenopackets retained 6382 cases after 3206 inclusion-stage exclusions; requiring a MONDO mapping into one of the four analysed disease categories then gave the eligible pool of 4670. The largest single exclusion reason was disease scope: 1982 cases under the MONDO chromosomal-disorder or mitochondrial-disease roots (1982/3206) fall outside the single-causal-gene, HGNC nuclear protein-coding task design. No result in the study speaks to either class.

Table S9: Stratum sampling rates and Horvitz–Thompson design weights, from P1's released inclusion probabilities. The inclusion probability is the number *drawn* divided by the eligible pool, because the draw defines the design, and the design weight is its reciprocal. 1050 cases were drawn; three neurological cases whose causal genes (*RNU2-2*, *RNU4-2*) are not protein-coding were removed after, and independently of, the draw, because no protein-coding candidate list can be built for them. Those are analytic exclusions, not part of the sampling design, so the neurological weight is $3144/250 = 12.58$ (not $3144/247 = 12.73$) and the 247 retained cases represent the protein-coding part of that stratum. The disproportionate design was chosen for subgroup power, not to mirror prevalence, which is why design-weighted estimates are reported alongside unweighted ones throughout. Produced by `scripts/eval/revision/design_weighted.py`.

| MONDO stratum | Eligible pool | Drawn | Analytic $n$ | Sampling rate | Design weight |
| --- | ---: | ---: | ---: | ---: | ---: |
| Developmental | 464 | 250 | 250 | 53.9 % | 1.86 |
| Immunological | 390 | 300 | 300 | 76.9 % | 1.30 |
| Metabolic | 672 | 250 | 250 | 37.2 % | 2.69 |
| Neurological | 3144 | 250 | 247 | 8.0 % | 12.58 |
| Total | 4670 | 1050 | 1047 | 22.5 % | — |

The standard variant excludes only the causal gene; a post-hoc check found none of its 51 303 distractors annotated to the case's causal disease. The remaining genes were treated as benchmark distractors but were not assumed to be clinically proven negatives: 26.5 % of standard and all hard distractors are annotated to some other disease, and a distractor may explain part of a phenotype or acquire a link in later curation.

# S10 Hard-cohort difficulty and construction bias

Cross-class comparisons on this variant carry an acknowledged construction bias—distractors are selected by phenotype-semantic similarity over the same curated resource the knowledge-base tools read, so such a tool faces a list built to defeat it—and P1 recommends the standard variant for cross-class claims. The hard-cohort margins over Exomiser ($+0.152^\star$) and LIRICAL ($+0.106$, $p = 0.157$) are therefore supportive, not load-bearing. The overlap pattern is preserved and larger (Figure S10): LIRICAL collapses from 0.774 to 0.284, a 49-pp drop against 20 pp on the standard cohort, while GenoAgent improves from 0.271 to 0.390. Retrieval is not the bottleneck—overlap-absent hard top-10 reached 0.812.

On the hard cohort, the relative result should not be mistaken for an adequate absolute one (overlap-absent top-1 0.390), and cross-class comparisons carry the construction bias that Cell R quantifies (Limitation 6 of the main text). What the hard cohort does establish cleanly is where the open problem lies. Retrieval is not the bottleneck, and the rank-1 rationale remains as faithful as on the standard cohort (0.507 against 0.480; Table S7). What degrades is grounded discrimination among phenotype-similar candidates.

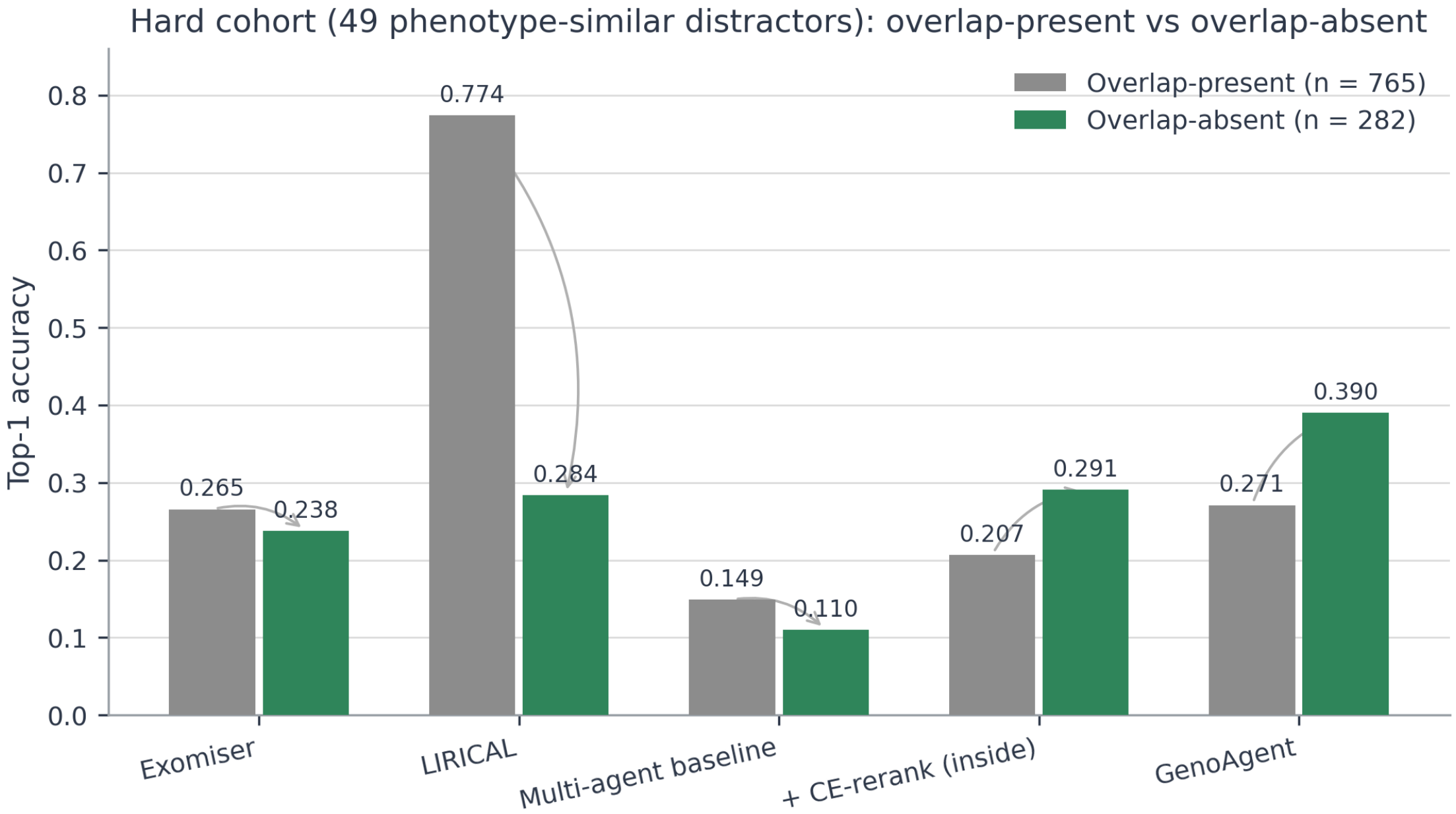


Figure S10: Hard cohort: overlap-present ($n = 765$) versus overlap-absent ($n = 282$) top-1 accuracy per system. The overlap pattern is preserved and larger—LIRICAL collapses from 0.774 to 0.284, a 49-pp drop against 20 pp on the standard cohort, while GenoAgent and +CE-rerank improve. Both strata are read from the same hard candidate lists, so the contrast isolates annotation overlap rather than list difficulty. Cross-class comparisons on this variant carry a construction bias against phenotype-similarity scorers, quantified in the main text using Cell R.

# S11 Computational and cost profile

The full evaluation completed in ∼24 h of local compute on a single RTX 5090. No cloud API is used at inference; the only cloud spend is evaluation-only (the GPT-4o grounding judge and the frontier-LLM ablation), totalling $117.82. Apart from the runs listed in Table S11, every analysis is a re-analysis of saved per-case artefacts and required no further inference or API spend; the prompt-sensitivity replay used ∼55 min of local GPU time.

Table S11: Per-cell operational profile and evaluation-only cloud spend.

| Cell | System | $n$ | Wall (h) | s/case | Hardware | Cost (USD) | Local |
|---|---|---:|---:|---:|---|---:|:---:|
| D | Multi-agent baseline | 1047 | 4.8 | 16.5 | 1 GPU + Qdrant | 0.00 | ✓ |
| K | Exomiser (HPO-only) | 1047 | 0.8 | 2.7 | CPU only | 0.00 | ✓ |
| L | +CE-rerank | 1047 | 6.2 | 21.3 | 1 GPU + Qdrant | 0.00 | ✓ |
| M | LIRICAL (HPO-only) | 1047 | 1.4 | 4.8 | CPU only | 0.00 | ✓ |
| S | **GenoAgent** | 1047 | 7.6 | 26.1 | 1 GPU + Qdrant + vLLM | 0.00 | ✓ |
| N | RRF ensemble | 1047 | $<0.1$ | $<0.1$ | post-hoc | 0.00 | ✓ |
| O | LLM-only (no retrieval) | 1047 | 3.1 | 10.5 | 1 GPU + vLLM | 0.00 | ✓ |
| — | RAGAS (GPT-4o judge) | 600 | — | — | OpenAI API | 95.00 | — |
| — | DeepEval (withdrawn) | 100 | — | — | OpenAI API | 1.40 | — |
| — | LLM-family ablation | $300 \times 3$ | — | — | OpenRouter API | 21.42 | — |
| — | Prompt sensitivity | $152 \times 3$ | 0.8 | 7.0 | 1 GPU + vLLM | 0.00 | ✓ |
| — | **Total (evaluation-only cloud)** | — | — | — | — | **117.82** | — |

## S12 Reproducing every number

Every number in the manuscript and this supplement comes from a committed script in `scripts/eval/revision/` and a machine-readable file in `reports/p2_revision/`, both archived at the code DOI `10.5281/zenodo.24664266` (Zenodo, release v1.9); Table S12 maps one to the other. Pinned inputs (moved from the main-text Data availability statement): Phenopacket Store v0.1.26 (CC BY 4.0), HPO v2026-02-16, MONDO v2026-03-03, HGNC 2026-04-07, Exomiser v14.0.2 (`2402` bundle), LIRICAL v2.4.0, Qwen3-8B (Apache-2.0).

Table S12: Script-to-result map. Three gates re-verify these sources— `consistency_check.py` every printed value against the report JSON, `latex_lint.py` the structure, and `check_tripod_pointers.py` that every section named in the Table S1 checklist exists and that the typeset checklist and its machine-readable copy agree—with output archived as `i2_gate_run.txt`. The Table 1 block of `metric_audit.py`'s claim list is regenerated from the printed table by `gen_claimed_from_table1.py`, so the audit compares against the manuscript rather than against itself.

| Script | Results produced |
|---|---|
| `provenance_checks.py` | cohort-gating and baseline-version assertions; tie-handling |
| `interaction_test.py` | descriptive difference-in-differences contrast; system × overlap interaction (primary logistic GEE and the models of Table S16) |
| `distractor_audit.py` | distractor exclusion rule per candidate-list variant |
| `render_supp_tables.py` | row bodies of Tables S2, S3, S13 and S16 |
| `cluster_inference.py` | publication-clustered intervals; paired tests; multiplicity (Table S2) |
| `design_weighted.py` | Horvitz–Thompson estimates (Table S3) |
| `annotation_density.py` | density adjustment; quintile-stratified check |
| `zero_density_stratum.py` | the Z/P partition and its gradients |
| `resnik_ranker.py` | Cell R; hard-variant construction-bias bound |
| `metric_audit.py` | all cells × metrics × subsets; diff against every value reported in the manuscript |
| `verify_perfect_cells.py` | re-derivation of the three cells at 1.000 (Table S13) from the per-case artefacts |
| `judge_provenance.py` | judge-run intervals; triage operating characteristics; as-run vs error-excluded ablation (Tables S5, S7) |
| `prompt_sensitivity.py` | the prompt replay (Table S6) |
| `render_revision_figures.py` | all figures and the auto-generated prompt macros |
| `consistency_check.py` | gate: manuscript values vs. report JSON |
| `latex_lint.py` | gate: undefined references, orphan labels, stale `\input` |

# S13 Every metric for every system and subset

Table S13: Top-1, top-5, top-10, MRR and NDCG@10 for every system on the full cohort and both overlap strata, for both candidate-list variants, with case and publication counts. Values marked † reach exactly 1.000 and are exact, not rounded; each is 282/282 over the complete overlap-absent subset, re-derived from the per-case artefacts by `verify_perfect_cells.py`. Chance level for top-10 in a 50-gene list is 0.200. Cell O was not run on the hard variant.

| Cell | Subset | $n$ (pub) | top-1 | top-5 | top-10 | MRR | NDCG@10 |
|---|---|---|---|---|---|---|---|
| *Standard candidate lists (49 random distractors)* | | | | | | | |
| K | Full cohort | 1047 (415) | 0.691 | 0.821 | 0.859 | 0.754 | 0.775 |
| M | Full cohort | 1047 (415) | 0.924 | 0.989 | 0.999 | 0.953 | 0.964 |
| D | Full cohort | 1047 (415) | 0.460 | 0.581 | 0.628 | 0.530 | 0.542 |
| L | Full cohort | 1047 (415) | 0.698 | 0.791 | 0.814 | 0.745 | 0.756 |
| S | Full cohort | 1047 (415) | 0.726 | 0.798 | 0.817 | 0.766 | 0.773 |
| N | Full cohort | 1047 (415) | 0.776 | 0.856 | 0.903 | 0.819 | 0.834 |
| O | Full cohort | 1047 (415) | 0.511 | 0.626 | 0.697 | 0.575 | 0.594 |
| R | Full cohort | 1047 (415) | 0.926 | 0.998 | 0.999 | 0.959 | 0.969 |
| K | Overlap-present | 765 (322) | 0.658 | 0.783 | 0.834 | 0.720 | 0.742 |
| M | Overlap-present | 765 (322) | 0.978 | 0.997 | 0.999 | 0.987 | 0.990 |

| Cell | Subset | $n$ (pub) | top-1 | top-5 | top-10 | MRR | NDCG@10 |
|---|---|---|---|---|---|---|---|
| D | Overlap-present | 765 (322) | 0.455 | 0.561 | 0.610 | 0.519 | 0.529 |
| L | Overlap-present | 765 (322) | 0.652 | 0.742 | 0.767 | 0.699 | 0.709 |
| S | Overlap-present | 765 (322) | 0.677 | 0.749 | 0.771 | 0.718 | 0.725 |
| N | Overlap-present | 765 (322) | 0.748 | 0.820 | 0.877 | 0.789 | 0.803 |
| O | Overlap-present | 765 (322) | 0.454 | 0.573 | 0.665 | 0.522 | 0.545 |
| R | Overlap-present | 765 (322) | 0.973 | 0.997 | 0.999 | 0.984 | 0.988 |
| K | Overlap-absent | 282 (93) | 0.780 | 0.926 | 0.926 | 0.846 | 0.865 |
| M | Overlap-absent | 282 (93) | 0.777 | 0.965 | $1.000^{\dagger}$ | 0.861 | 0.895 |
| D | Overlap-absent | 282 (93) | 0.475 | 0.635 | 0.677 | 0.559 | 0.578 |
| L | Overlap-absent | 282 (93) | 0.823 | 0.922 | 0.940 | 0.870 | 0.885 |
| S | Overlap-absent | 282 (93) | 0.858 | 0.933 | 0.940 | 0.896 | 0.905 |
| N | Overlap-absent | 282 (93) | 0.851 | 0.954 | 0.972 | 0.900 | 0.916 |
| O | Overlap-absent | 282 (93) | 0.667 | 0.770 | 0.784 | 0.718 | 0.727 |
| R | Overlap-absent | 282 (93) | 0.798 | $1.000^{\dagger}$ | $1.000^{\dagger}$ | 0.892 | 0.920 |
| *Hard candidate lists (49 phenotype-similar distractors)* | | | | | | | |
| K | Full cohort | 1047 (415) | 0.258 | 0.465 | 0.505 | 0.360 | 0.383 |
| M | Full cohort | 1047 (415) | 0.642 | 0.779 | 0.810 | 0.707 | 0.726 |
| D | Full cohort | 1047 (415) | 0.138 | 0.373 | 0.508 | 0.260 | 0.302 |
| L | Full cohort | 1047 (415) | 0.229 | 0.515 | 0.646 | 0.362 | 0.418 |
| S | Full cohort | 1047 (415) | 0.303 | 0.553 | 0.645 | 0.421 | 0.463 |
| N | Full cohort | 1047 (415) | 0.425 | 0.635 | 0.777 | 0.535 | 0.581 |
| R | Full cohort | 1047 (415) | 0.572 | 0.752 | 0.801 | 0.657 | 0.687 |
| K | Overlap-present | 765 (322) | 0.265 | 0.459 | 0.501 | 0.363 | 0.384 |
| M | Overlap-present | 765 (322) | 0.774 | 0.910 | 0.925 | 0.833 | 0.853 |
| D | Overlap-present | 765 (322) | 0.149 | 0.370 | 0.498 | 0.265 | 0.304 |
| L | Overlap-present | 765 (322) | 0.207 | 0.472 | 0.590 | 0.331 | 0.379 |
| S | Overlap-present | 765 (322) | 0.271 | 0.510 | 0.583 | 0.383 | 0.418 |
| N | Overlap-present | 765 (322) | 0.465 | 0.677 | 0.826 | 0.576 | 0.626 |
| R | Overlap-present | 765 (322) | 0.693 | 0.868 | 0.918 | 0.772 | 0.806 |
| K | Overlap-absent | 282 (93) | 0.238 | 0.482 | 0.518 | 0.352 | 0.378 |
| M | Overlap-absent | 282 (93) | 0.284 | 0.426 | 0.496 | 0.364 | 0.381 |
| D | Overlap-absent | 282 (93) | 0.110 | 0.383 | 0.535 | 0.246 | 0.298 |
| L | Overlap-absent | 282 (93) | 0.291 | 0.631 | 0.798 | 0.446 | 0.521 |
| S | Overlap-absent | 282 (93) | 0.390 | 0.670 | 0.812 | 0.523 | 0.584 |
| N | Overlap-absent | 282 (93) | 0.316 | 0.521 | 0.645 | 0.424 | 0.462 |
| R | Overlap-absent | 282 (93) | 0.245 | 0.436 | 0.486 | 0.342 | 0.367 |

# S14 Annotation density in detail

The strata differ in curation depth, in a measure-dependent direction—one difference is partly mechanical. On *total* annotation rows, overlap-present diseases are far more deeply curated, as expected: median 53 (IQR 32–81) against 27 (IQR 16–38), Mann–Whitney $p = 9.7 \times 10^{-39}$. Excluding rows that cite the case's own source publication—the step that measures curation depth

supported by independent sources, although it does not eliminate confounding between annotation density and overlap status—reverses the ordering to 18 (IQR 3–52) against 27 ($p = 9.1 \times 10^{-5}$). Part of that reversal is arithmetic, since rows are removed from one arm only; what is not arithmetic is the shape: the own-source-excluded distribution for overlap-present cases is *bimodal*, with 173 of its 765 cases holding *zero* other-source annotation rows against none of the 282 overlap-absent cases. Overlap-present thus holds both the most and the least independently curated diseases; the second group is analysed in Section S15.

Adjusting for log density cuts cleanly between the two readings. The common rise of the systems that do not read the pinned annotation file is largely a density effect: Exomiser's crude $+0.180$ coefficient falls to $+0.040$ ($p = 0.36$; 78 % attenuation), GenoAgent's $+0.166$ to $+0.065$ ($p = 0.12$) and the LLM-only control's $+0.100$ to $-0.004$ ($p = 0.94$, fully explained). LIRICAL's drop does not attenuate at all, $-0.166$ to $-0.171$ ($p = 4.5 \times 10^{-6}$), and a quintile-stratified comparison assuming no functional form agrees (LIRICAL $-0.201 \rightarrow -0.178$; Exomiser $+0.123 \rightarrow -0.002$; GenoAgent $+0.181 \rightarrow +0.071$). The interaction survives with modest reduction: GenoAgent versus LIRICAL $+0.382 \rightarrow +0.304$ ($p = 3.3 \times 10^{-4}$), Exomiser versus LIRICAL $+0.324 \rightarrow +0.216$ ($p = 1.0 \times 10^{-7}$) and the LLM-only control versus LIRICAL $+0.414 \rightarrow +0.325$ ($p = 0.006$). Curation depth therefore explains the general rise on the overlap-absent subset and none of LIRICAL's reversal—a pattern consistent with differential sensitivity to the indexed annotation resource, although residual differences between the overlap strata prevent a causal interpretation.

One property of the covariate bounds this adjustment: own-source exclusion is vacuous for overlap-absent cases only, so the covariate is measured asymmetrically with respect to treatment and the adjusted coefficients are a sensitivity analysis, not an unbiased causal adjustment. The quintile comparison and the zero-density stratum of Section S15, which conditions on an observable instead of adjusting for one, are less exposed. Together they leave the obvious alternative explanation measured and unable to account for the finding, without claiming leakage has been proven.

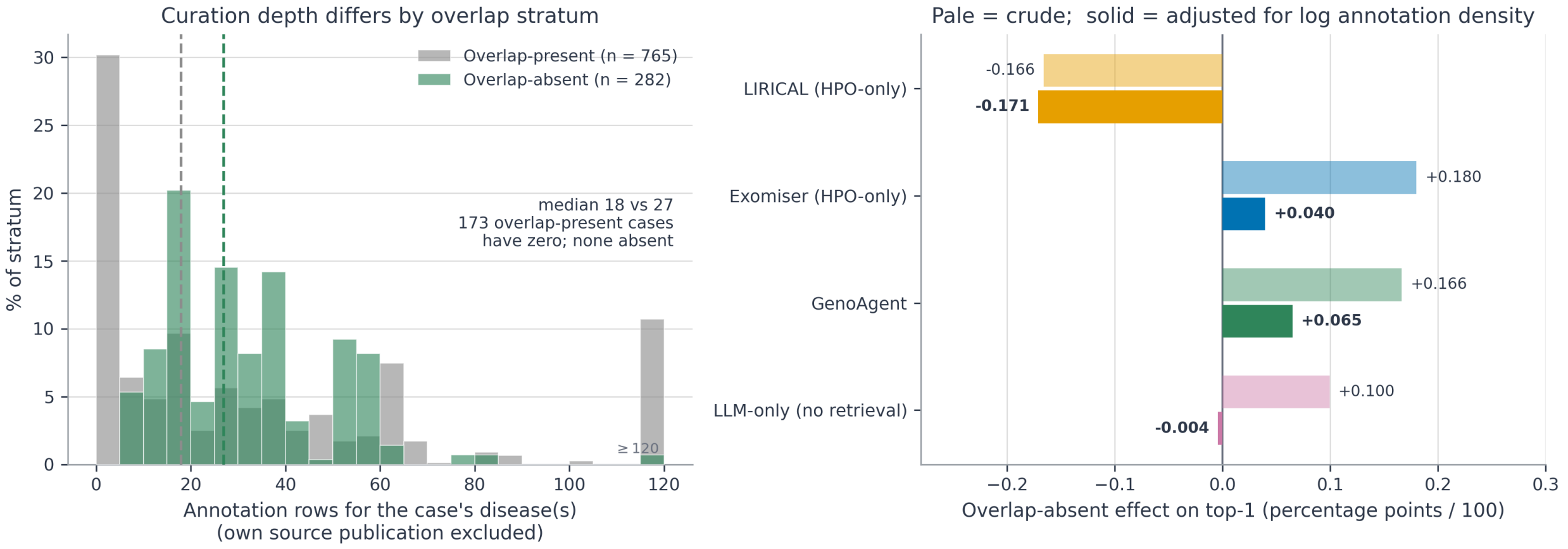


Figure S14: Annotation density and the overlap effect. Left: distribution of `phenotype.hpoa` rows per case (own source publication excluded) by overlap stratum, as a percentage of each stratum. Right: each system's overlap coefficient before and after adjustment for $\log(1 + \text{density})$ in a publication-clustered GEE. Density explains most of the common rise shared by the systems that do not read the pinned annotation file and none of LIRICAL's fall.

# S15 The zero-density stratum

The bimodality isolates a sharper instrument than the binary flag. For 173 of the 765 overlap-present cases, `phenotype.hpoa` holds *no* annotation for the causal gene's disease from any source other than the case's own publication, so LIRICAL's entire knowledge of that disease derives from the paper the case was transcribed from; no overlap-absent case has this property, by construction. Partitioning overlap-present into that zero-density stratum (Z, $n = 173$ from 79 publications) and the remainder (P, $n = 592$ from 244) provides an informative sensitivity analysis in a subgroup with minimal independent annotation support: maximal overlap with minimal independent curation against ordinary levels of both.

Table S15 gives the result. Every other system falls heavily from P to Z—the LLM-only control 0.568 to 0.064, Exomiser 0.792 to 0.197, GenoAgent 0.772 to 0.353—as expected: zero-density diseases are obscure and little written about. LIRICAL does not move: 0.976 on P against 0.983 on Z, a gradient of $+0.006$ whose clustered interval $(-0.029, +0.035)$ contains zero and whose cluster-permutation $p$ is 0.96, while every other system's gradient is negative with an interval excluding zero and $p \leq 10^{-4}$ (the resolution floor of 10 000 permutations). A tool unaffected where every other system collapses behaves as though the case's own source publication were sufficient—which, for these 173 cases, is precisely what its knowledge base contains. Conditioning on an observable rather than adjusting for one, this does not inherit the measurement asymmetry of the density covariate (Section S14).

Two qualifications. Z and P are not exchangeable—the strata differ in difficulty as well as exposure—so the informative quantity is not any single gradient but LIRICAL's flatness across a boundary that flattens everything else. And GenoAgent's own collapse on Z (0.353) is plain: with essentially no independent literature there is little to retrieve, the mirror image of the curated tools' limitation.

Table S15: The zero-density stratum. Z holds overlap-present cases whose disease has no `phenotype.hpoa` annotation from any source other than the case's own publication; P holds the remaining overlap-present cases. Top-1 with counts; gradient is $Z - P$ with a publication-clustered 95 % interval and a cluster-level permutation $p$. Produced by `scripts/eval/revision/zero_density_stratum.py`.

| **Cell** | **System** | **Z** | **P** | **Ovl-abs.** | $\mathbf{Z - P}$ | **CI (clustered)** | $p$ |
|:---:|:---|---:|---:|---:|---:|:---|---:|
| | | $n=173$ | $n=592$ | $n=282$ | | | |
| M | LIRICAL (HPO-only) | **0.983** (170) | **0.976** (578) | 0.777 | $\mathbf{+0.006}$ | $(-0.029, +0.035)$ | **0.96** |
| K | Exomiser (HPO-only) | 0.197 (34) | 0.792 (469) | 0.780 | $-0.596$ | $(-0.695, -0.484)$ | $\leq 10^{-4}$ |
| L | +CE-rerank | 0.335 (58) | 0.745 (441) | 0.823 | $-0.410$ | $(-0.527, -0.282)$ | $\leq 10^{-4}$ |
| S | **GenoAgent** | 0.353 (61) | 0.772 (457) | 0.858 | $-0.419$ | $(-0.536, -0.293)$ | $\leq 10^{-4}$ |
| D | Multi-agent baseline | 0.197 (34) | 0.530 (314) | 0.475 | $-0.334$ | $(-0.459, -0.204)$ | $\leq 10^{-4}$ |
| O | LLM-only (no retr.) | 0.064 (11) | 0.568 (336) | 0.667 | $-0.504$ | $(-0.600, -0.394)$ | $\leq 10^{-4}$ |

# S16 The system-by-overlap interaction under every model fitted

The primary model is a logistic GEE of per-case top-1 correctness on system, overlap status and their interaction, with source publication as the clustering unit and LIRICAL as the reference system. Each row is one case scored by one system; all rows from one publication form one cluster,

so the robust (sandwich) standard errors absorb both the repeated scoring of each case by several systems and the dependence among cases from one publication. The working correlation affects efficiency, not the validity of those errors, so the independence structure is a sensitivity check. The identity-link GEE puts the interaction on the probability scale; its point estimates equal the difference-in-differences of the cell means because the model is saturated. The linear mixed model with a publication random intercept gives the same point estimates but model-based standard errors that treat the several systems’ scores on one case as conditionally independent; they are smaller than the cluster-robust ones for every system (0.035 against 0.046–0.112 on the probability scale), which is why its $p$-values (as small as $10^{-32}$) are not used for inference.

Table S16: System $\times$ overlap interaction against LIRICAL under every model fitted. OR: odds ratio for the interaction (logistic models); otherwise the coefficient on the probability scale. SE: robust standard error for the GEEs (log-odds scale for the logistic models), model-based for the mixed model.

| **Contrast** | **System** | **Estimate** | **95% CI** | **SE** | $p$ |
| --- | --- | --- | --- | --- | --- |
| *Logistic GEE, exchangeable (primary)* | | | | | |
| K vs M | Exomiser (HPO-only) | OR 16.1 | (8.3, 31.3) | 0.338 | $2.0 \times 10^{-16}$ |
| D vs M | Multi-agent baseline | OR 9.8 | (3.9, 24.5) | 0.470 | $1.2 \times 10^{-6}$ |
| L vs M | + CE-rerank (inside) | OR 21.2 | (8.1, 55.0) | 0.488 | $3.9 \times 10^{-10}$ |
| S vs M | GenoAgent | OR 24.2 | (9.0, 64.7) | 0.502 | $2.2 \times 10^{-10}$ |
| O vs M | LLM-only (no retrieval) | OR 21.4 | (6.7, 68.4) | 0.592 | $2.3 \times 10^{-7}$ |
| *Logistic GEE, independence* | | | | | |
| K vs M | Exomiser (HPO-only) | OR 23.4 | (11.1, 49.4) | 0.381 | $1.4 \times 10^{-16}$ |
| D vs M | Multi-agent baseline | OR 13.7 | (5.1, 37.3) | 0.510 | $2.8 \times 10^{-7}$ |
| L vs M | + CE-rerank (inside) | OR 31.3 | (10.6, 92.6) | 0.553 | $4.8 \times 10^{-10}$ |
| S vs M | GenoAgent | OR 36.5 | (11.9, 112.2) | 0.573 | $3.3 \times 10^{-10}$ |
| O vs M | LLM-only (no retrieval) | OR 30.5 | (8.7, 107.4) | 0.642 | $1.0 \times 10^{-7}$ |
| *Identity GEE, exchangeable* | | | | | |
| K vs M | Exomiser (HPO-only) | +0.324 | (+0.234, +0.414) | 0.046 | $1.8 \times 10^{-12}$ |
| D vs M | Multi-agent baseline | +0.222 | (+0.059, +0.384) | 0.083 | 0.008 |
| L vs M | + CE-rerank (inside) | +0.372 | (+0.216, +0.527) | 0.080 | $2.9 \times 10^{-6}$ |
| S vs M | GenoAgent | +0.382 | (+0.228, +0.537) | 0.079 | $1.2 \times 10^{-6}$ |
| O vs M | LLM-only (no retrieval) | +0.414 | (+0.195, +0.633) | 0.112 | $2.1 \times 10^{-4}$ |
| *Identity GEE, independence* | | | | | |
| K vs M | Exomiser (HPO-only) | +0.324 | (+0.234, +0.414) | 0.046 | $1.8 \times 10^{-12}$ |
| D vs M | Multi-agent baseline | +0.222 | (+0.059, +0.384) | 0.083 | 0.008 |
| L vs M | + CE-rerank (inside) | +0.372 | (+0.216, +0.527) | 0.080 | $2.9 \times 10^{-6}$ |
| S vs M | GenoAgent | +0.382 | (+0.228, +0.537) | 0.079 | $1.2 \times 10^{-6}$ |
| O vs M | LLM-only (no retrieval) | +0.414 | (+0.195, +0.633) | 0.112 | $2.1 \times 10^{-4}$ |
| *Linear mixed model, publication intercept* | | | | | |
| K vs M | Exomiser (HPO-only) | +0.324 | (+0.255, +0.393) | 0.035 | $2.8 \times 10^{-20}$ |
| D vs M | Multi-agent baseline | +0.222 | (+0.153, +0.290) | 0.035 | $2.8 \times 10^{-10}$ |
| L vs M | + CE-rerank (inside) | +0.372 | (+0.303, +0.440) | 0.035 | $3.4 \times 10^{-26}$ |
| S vs M | GenoAgent | +0.382 | (+0.313, +0.451) | 0.035 | $1.3 \times 10^{-27}$ |
| O vs M | LLM-only (no retrieval) | +0.414 | (+0.345, +0.483) | 0.035 | $3.8 \times 10^{-32}$ |

# S17 Index construction and prompt design

Retrieval runs against a frozen PMC Open Access index of 52 777 395 chunks built to 2026-05. Articles were parsed from JATS XML and segmented section-aware into 512-token chunks with 50-token overlap under the PubMedBERT tokeniser (`NeuML/pubmedbert-base-embeddings`, revision `b79526d6`). Chunks were embedded with the same model at 768 dimensions and indexed in Qdrant v1.14.1 with both dense HNSW and BM25 sparse vectors. Retrieval is hybrid. A dense and a sparse prefetch, each four times the requested depth, were combined using Qdrant's built-in reciprocal rank fusion implementation with its default fusion parameters. On the pinned v1.14.1, this scores each branch as $1/(2 + r)$ over zero-based ranks $r$, an engine constant ($k = 2$) that is not configurable before Qdrant v1.16.0. The build recipe and its verification procedure are released with P1 (build recipe DOI `10.6084/m9.figshare.32814491`).

Evidence is assembled per candidate gene. For each gene, 50 chunks are retrieved (fused from 200 dense and 200 sparse candidates); the MedCPT cross-encoder rescores them and the top 10 are kept. The LEA then reads three chunks for each of the top 15 candidates. All LEA inference is a single pass at temperature 0 with seed 42, served locally by vLLM 0.20.1. The instruction contains no exemplars and requests no chain-of-thought. No prompt A/B selection was performed, and no cohort case and no ablation case was used to develop or tune the prompt. The LEA must emit a fixed JSON contract, read by a tolerant parser so that a formatting failure is recorded as such rather than scored as a bad ranking. Two paraphrases of the instruction are replayed as a sensitivity analysis (Table S6).

# S18 Comparator configuration, tie-handling and rank-1 resolution

## S18.1 Comparator configuration

A post-hoc rank-level ensemble of M and S (**Cell N**) supports the complementarity analysis. This rank-level ensemble of LIRICAL and GenoAgent was implemented separately using conventional RRF with $k = 60$ (Cormack et al., SIGIR 2009); because it fuses system outputs, it is distinct from the engine's internal fusion described in Section S17. DeepRare (Zhao et al., *Nature* 2026) is excluded from the head-to-head for the output-unit and knowledge-source reasons given in the main text (Background and Significance).

Two further cells bound the comparison. The **LLM-only no-retrieval control (Cell O)** isolates the joint contribution of retrieval and the agentic workflow. The same Qwen3-8B backend ranks each case's 50 candidates from parametric knowledge alone: identical phenotypes and candidate list, the same temperature-0 decoding, and no retrieval, Critic or evidence. A tolerant parser ensures that the measurement reflects ranking ability rather than output formatting. Unrecoverable replies (8 of 1047, 0.8 %) fall back to the per-case seed-shuffled order, which carries no positional signal about the causal gene. In none of the eight did the causal gene land at rank 1, so the control's score is not depressed by formatting failure.

Phen2Gene (Zhao et al., *NAR Genom Bioinform* 2020) was not run. As a curated-resource consumer, it occupies the same position on the exposure spectrum as LIRICAL and Cell R, and that spectrum is already instrumented at zero (Cell O), intermediate (Exomiser; see the main text's knowledge-source paragraph) and full exposure (LIRICAL, Cell R).

### S18.2 Candidate-list scoring and tie-handling

Both curated baselines rank genome-wide; their rankings are restricted post hoc to the case's 50 candidates, preserving relative order, with unscored candidates placed last. Their tie-break rules differ, but rank-1 ties are rare for both (mean 1.01 and 1.00 tied candidates). The causal gene loses a tie-break in 5 cases for Exomiser and in none for LIRICAL, so the asymmetry does not materially affect any reported comparison. Ties are consequential only inside the agentic pipeline, where they are analysed explicitly (below).

### S18.3 Rank-1 resolution inside the agentic pipeline

Cell O nonetheless outperforms Cell D by 5 pp. The cause is rank-1 *resolution*, not harmful retrieval: Cell D's aggregator leaves a mean of 7.7 genes tied at the top score, the causal gene loses that tie-break in 14.5 % of cases (resolving those alone would give 0.606), and Cell O produces almost no ties (mean 1.4). The cross-encoder therefore contributes mainly by *discriminating among evidence already returned*, halving the tie burden at rank 1 ($7.7 \rightarrow 4.7$): rank-1 discrimination, not recall, is the binding constraint throughout, as the hard cohort confirms independently (Section S10).

## S19 The influential publication

In the main text's primary contrast, 20 of the 22 net discordances favouring GenoAgent over Exomiser on the overlap-absent subset arise from one publication (PMID 30968594). The influential publication's 20 cases all concern 21-hydroxylase deficiency (*CYP21A2*, OMIM:201910) described by three- to five-term endocrine phenotypes. Exomiser did not fail through an identifier or configuration artefact—it assigned *CYP21A2* a non-zero hiPhive score in every instance yet ranked it 24th–42nd of 50—and the LLM-only control, like GenoAgent, recovered the gene in all 20 cases, so the association is almost certainly parametric rather than retrieval-dependent. This reinforces Limitation 3 of the main text: the discordance is genuine but is not evidence for the retrieval-augmented pipeline.

## S20 Recency and the knowledge-pin asymmetry

Exomiser's top-1 fell from 0.847 (509/601) pre-2020 to 0.480 (214/446) post-2020, a 37-pp decline and the largest of any system; GenoAgent declined 27 pp ($0.839 \rightarrow 0.574$) and its post-2020 advantage over Exomiser ($+0.094$, Holm $p = 0.002^{\star}$) was $2.7\times$ the full-cohort margin ($+0.035$), against a pre-2020 tie of $-0.008$. This pattern is consistent with a publication–curation lag, although the use of non-temporally matched knowledge resources prevents causal attribution to that mechanism. LIRICAL rose paradoxically from 0.915 to 0.935, traced to a 12.6-pp higher overlap rate on post-2020 cases (80.3 % against 67.7 %). The crossed post-2020 $\times$ overlap-absent cell must be read as a **qualitative probe**: 88 cases but only 18 publications, one contributing 35, and the S-vs-LIRICAL contrast within it far from significant under clustering ($p = 0.78$).

The recency pattern is not explained by GenoAgent's three-month-later knowledge pin (`phenotype.hpoa` v2026-02-16 vs PMC OA 2026-05). Only 340 of the 12 581 retrieved PMC articles postdate the pin (2.7 % of retrieved chunks, though touching 515 cases), and a three-month window cannot produce a 37-pp difference spanning years of publication. The pattern is consistent with the publication–curation lag, although resources that are not temporally matched to each case prevent

attributing it to that mechanism.

# S21 Extended discussion: use scenarios, generalisability and future work

The scenarios in this section are hypotheses suggested by benchmark results, not validated clinical recommendations. None was tested with clinical users or in a diagnostic workflow, and the authors make no claim about clinical utility.

## Rank-1 precision versus shortlist recall

GenoAgent's advantage, where it exists, is concentrated at rank 1; at deeper cut-offs, both curated baselines retain an edge. On the full cohort, Exomiser exceeds GenoAgent at top-5 (0.821 vs 0.798), top-10 (0.859 vs 0.817) and NDCG@10 (0.775 vs 0.773). On the overlap-absent subset, LIRICAL reaches top-10 = 1.000 against GenoAgent's 0.940 (Table S13). The systems are therefore complementary. GenoAgent's top-1 accuracy exceeded that of the curated tools only in some comparisons and subsets (for example, overlap-absent and post-2020 cases), whereas the curated tools more often placed the causal gene within a shortlist. If these properties carried over to practice, which this study does not test, rank-1 precision would matter most for triage-like uses and shortlist recall for exhaustive review. These data better support running both kinds of tool than replacing either.

## Explainability

On explainability, an external judge's faithfulness score (AUROC 0.74) is a promising but not yet validated triage signal. The system's self-reported confidence (AUROC 0.56) is no substitute for it, and the routing rule built on self-reported confidence is withdrawn (main text, Explanation quality and the triage question).

## Generalisability

The cohort inherits four distributional features that bound generalisability. First, Phenopacket Store curates cases from previously published case reports, so systematically under-published conditions and populations are under-represented. Second, PMC OA is overwhelmingly English-language. Third, the disproportionate stratification was chosen for subgroup power, not to mirror prevalence. This is why design-weighted estimates are reported alongside unweighted ones, and why per-MONDO findings are architectural-class evidence rather than prevalence estimates. Fourth, chromosomal disorders and mitochondrial disease were excluded at cohort construction (1982 cases, the single largest inclusion-stage exclusion, 1982/3206), so no result here speaks to either class. That exclusion also removes nuclear-encoded mitochondrial disease, which the task design could in principle accommodate. Every result here is therefore scoped to nuclear, single-gene Mendelian disease. In addition, HPO terms are assigned by upstream clinicians, so GenoAgent inherits any source-stage phenotyping bias.

## Where GenoAgent does not lead

GenoAgent does not uniformly dominate. Exomiser retains an advantage on overlap-absent developmental cases ($K = 0.902$ vs $S = 0.859$, $n = 92$) and on shortlist recall generally.

## Future work

Future work should proceed on two fronts. For evaluation methodology, the priority, directly motivated by the main text's cluster-robust analysis, is an evaluation cohort constructed to maximise the number of independent source publications rather than the number of cases, since that number is the binding constraint on statistical power identified here. For the system, the priorities are a phenotype-aware evidence assessor targeting the rank-1 discrimination gap that the hard cohort exposes; extension from gene ranking to variant-level criterion assignment, where both the output unit and the reference standard change; a clinical-geneticist panel rating LEA rationales; and prospective evaluation in a real clinical-genetics workflow.



\end{document}